# Evidence for Size-Induced Ferroelectricity in Antiferroelectric $DyScO_3$

*Zhiyao Liang,[#] Yi Wang,[#] Hongwei Dai,[#] Xue Ma, Feng Liu, Deyang Chen, Bin Xu, Kelvin Hong-Liang Zhang,* Xian-Kui Wei**

Z. Liang, Y. Wang, H. Dai, F. Liu, K. H.-L. Zhang, X.-K. Wei
College of Chemistry and Chemical Engineering, Xiamen University, Xiamen 361005, China
Email: xkwei@xmu.edu.cn, kelvinzhang@xmu.edu.cn
X. Ma, B. Xu
Jiangsu Key Laboratory of Frontier Material Physics and Devices
School of Physical Science and Technology
Soochow University
Suzhou 215006, China
D. Chen
Guangdong Provincial Key Laboratory of Optical Information Materials and Technology, and Institute for Advanced Materials
South China Academy of Advanced Optoelectronics
South China Normal University
Guangzhou 510006, China
X.-K. Wei
[4]Innovation Laboratory for Sciences and Technologies of Energy Materials of Fujian Province (IKKEM)
Xiamen 361005, China

#These authors contribute equally to this work.

# Abstract

**Dielectric capacitors with ultrafast charge/discharge speed and high-power density have been widely utilized in electronic circuits, energy systems, and industrial equipment. However, the bottleneck issue of low energy storage density ($U_e$) for current material systems greatly impedes their integration in smart devices. Here, we report on observation of nanoscale size-induced antiferroelectric (*Pnma*) to ferroelectric (*R3c*-like) phase transition in wide-bandgap $DyScO_3$ crystals and thin films, which is confirmed by atomic-resolution electron microscopy, piezoresponse force microscopy and DFT calculations. Supported by experimental measurement of spontaneous polarization (~65.4 $\mu C\ cm^{-2}$) in the *R3c*-like phase, our evaluation yields that the theoretical limit of energy-storage density is up to $U_e \approx 299.8\ J\ cm^{-3}$ at 7 $MV\ cm^{-1}$. Specifically, the scaling coefficient of $U_e$ with the maximum electric field for $DyScO_3$ is estimated to be 1.13 times that of the best-performance relaxor ferroelectrics. Our findings establish a novel antiferroelectric system for to achieve higher energy-storage density and enable the design of miniaturized information-storage devices via the inverse size-scaling of ferroelectricity.**

# 1. Introduction

Recently, dielectric capacitors have received tremendous attention for their ultrahigh power density (up to $10^{9-10}$ W/kg) [1, 2], excellent voltage resistance, and temperature stability. Therefore, they are widely used in power management, communication, medical equipment, and automobile [3]. In dielectric ceramics, antiferroelectric (AFE) and relaxor ferroelectric (RFE) oxides are two important material systems. So far, studies have reported that the RFEs exhibit superior energy-storage performance. Over the past few years, the recoverable energy density ($U_e$) has been successively improved, e.g., from $U_e$ = 112 J $cm^{-3}$ (efficiency $\eta \approx 80\%$, ~4.7 MV $cm^{-1}$) in $BiFeO_3$-$BaTiO_3$-$SrTiO_3$ (BF-BT-ST) thin films [4] to 202 J $cm^{-3}$ ($\eta \approx 79\%$, ~7.0 MV $cm^{-1}$) in $Bi(Mg_{0.5}Ti_{0.5})O_3$-$SrTiO_3$ (BMT-ST)-based thin films [5, 6] and further increases to 261 J $cm^{-3}$ ($\eta \approx 79\%$, ~6.9 MV $cm^{-1}$) in $0.7Bi(Mg,Ti)O_3$-$0.3(Sr,Bi)TiO_3$ films (BMT-SBT) [7]. By means of relaxation-time modulation and dendritic nanopolar design, it has been reported that the $U_e$ can reach 191.7 J $cm^{-3}$ ($\eta > 90\%$, ~5.6 MV $cm^{-1}$) in two-dimensional (2D) materials sandwiched $MoS_2/BaTiO_3/MoS_2$ heterostructures [8] and 215.8 J $cm^{-3}$ ($\eta \approx 80.7\%$, ~7.4 MV $cm^{-1}$) in $PbZr_{0.53}Ti_{0.47}O_3$-MgO (PZT-MgO) thin films [9], respectively.

It is known that the RFEs exhibit a convex polarization-electric field ($P$-$E$) loop, which is intrinsically unfavorable for possessing a higher $U_e$ when comparing with AFEs with identical polarization ($P_m$), dielectric breakdown electric field ($E_b$) and energy loss ($U_{loss}$). In practice, such an adverse factor in RFEs is conquered by accommodating diverse chemical species, which helps to maximize $P_m$, $E_b$ and minimize $U_{loss}$ while maintaining an ideally insulating state (Figure 1a). In comparison, despite of a natural advantage endowed by the concave $P$-$E$ loop, the AFEs are not unveiled to store the highest $U_e$ so far. A literature survey shows that this is largely impeded by (1) a narrow chemical doping window [10, 11], (2) difficulty in controlling the energy loss, (3) insufficiently wide-enough bandgap, and (4) the scarcity of AFE systems. Therefore, control of the phase-transition process via chemical doping has been carried out to transform an AFE into a multi-level-transition AFE (ML-AFE) or relaxor AFE [12, 13] and to enhance the $U_e$ and $\eta$ (Figure 1b,c). Recently, an antipolar frustration strategy has been proposed to enhance the energy-storage performance in $LaScO_3$-modified $Pb(Zr,Hf)O_3$ (PZH-LS) thin films, yielding $U_e$ = 189 J $cm^{-3}$ ($\eta = 81\%$, ~ 5.5 MV $cm^{-1}$) with superior cyclic and temperature stability [14].

The expression of $U_e = \int_{P_r}^{P_m} EdP$ tells that simultaneously improving $P_m$ and coercive field ($E_c$) along with reducing the loop area can effectively enhance the $U_e$ and $\eta$. This tells that if the $P_m$ can reach a value comparable to the spontaneous polarization of ordinary FEs at $E \geq E_c$, utilization of an AFE with relatively smaller permittivity ($\varepsilon_r$) at the linear response region, i.e., $P = (\varepsilon_r\text{-}1)\varepsilon_0 E$ ($\varepsilon_0$ is the vacuum permittivity), offers a novel approach to enhance $U_e$, termed as a strong AFE (S-AFE) (Figure 1d). Compared with typical AFEs such as GeS, $AgNbO_3$ and $PbZrO_3$, which have relatively small bandgap ($E_g$) values (1.8 ~ 4.5 eV) (Figure 1e), the wide-$E_g$ (~ 5.8 eV) $RScO_3$ ($R$= La - Dy) exhibits antiparallel cationic displacive order and antiphase octahedral tilting ($a^-a^-c^+$ in Glazer’s notation) [15]. These structural motifs indicate that the $RScO_3$ family tends to be AFE, with $\varepsilon_r \approx$ 15 ~ 30 much smaller than that of $PbZrO_3$ ($\varepsilon_r \approx$ 200 ~ 500). Nonetheless, one fundamental issue is that the ground-state $RScO_3$ (space group *Pnma*) has not been demonstrated to be AFE so far [15-18]. The most probable reason is that, analogous to the early-stage study of $PbZrO_3$ [19], where the $E_c$ is larger than $E_b$, the macroscopic double *P-E* loop cannot be obtained under ambient conditions. Fundamentally, the $RScO_3$ exhibits intrinsically rigid long-range antipolar ordering [20]. Owing to this extreme structural rigidity, the thermodynamic threshold ($E_c$) for the AFE-FE phase transition is pushed far beyond the intrinsic $E_b$. As a result, the underlying antiferroelectricity of $RScO_3$ remains obscured [14, 21, 22], and a proper FE state - like the *R3c* phase in $PbZrO_3$ - has also not been unveiled in the $RScO_3$ system.

In spite of this, the rationality of this physical scenario is supported by our recent study on $DyScO_3$ (space group *Pnma*) lamellae crystals, which are thinned down along the [001] direction [18]. By performing atomic-resolution transmission electron microscopy (TEM), piezoresponse force microscopy (PFM) and first-principles calculations, we demonstrated that the surface charge transfer, with a critical thickness $t_c$ ~10 nm, can break the spatial inversion symmetry and drive an antiferrodistortive (AFD)-ferrodistortive (FD) phase transition [23]. Distinct from the ordinary FE phase, the FD phase is characterized by asymmetric Dy-Dy splitting and FD octahedral distortion. Furthermore, the polarization magnitude is inversely proportional to the specimen thickness at $t < t_c$, with $P \approx$ 25 ~ 50 $\mu C\ cm^{-2}$. Given its similarity to the transient FE phases observed in $PbZrO_3$ and $NaNbO_3$ [11, 24, 25], the result suggests the existence of a thickness-dependent ordinary FE phase in $DyScO_3$, although a so-called phase transition is absent in the structure-temperature phase diagram for the bulk crystal [16].

In this work, we carried out a systematic study on pseudocubic $[100]_p$-oriented $DyScO_3$ lamellae crystals by using atomic-resolution scanning transmission electron microscopy (STEM). Beyond our expectation, we found that the *Pnma* phase spontaneously evolves to an intermediate ferrielectric (FiE) phase as the specimen is thinned down to ~30 nm thick. Its structure is characterized by asymmetric Dy-Dy splitting, as evidenced by secondary harmonic generation (SHG). As the lattice constraint is partially lifted, the FiE phase further transforms to a distorted *R3c* phase with $P \approx 65.4$ $\mu C$ $cm^{-2}$. Supported by first-principles calculations, the size-dependent AFE-FE phase transition is corroborated by our piezoresponse force microscopy (PFM) investigations of $DyScO_3$ thin films. By utilizing the linear *P-E* loop of pure $LaScO_3$ and the transition slope of $PbZrO_3$, our evaluation yields that the upper-limit of energy-storage density in $DyScO_3$ is up to $U_e \approx 219.1$ and 299.8 J $cm^{-3}$ at 5 and 7 MV $cm^{-1}$, respectively. By confirming $DyScO_3$ as a new AFE, our findings shed light on the development of high-performance energy-storage capacitors with miniaturized architectures.

## 2. Results

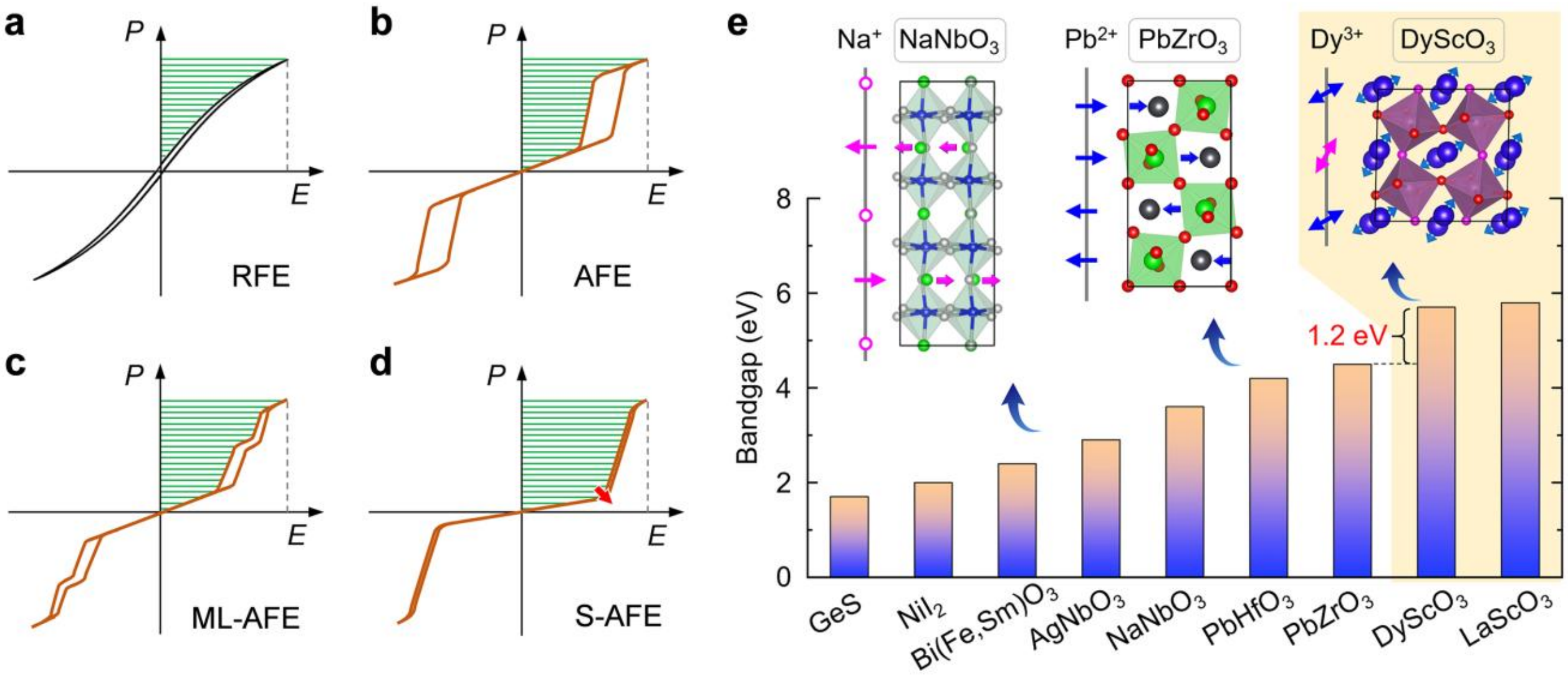

**Figure 1.** Comparison of energy storage between convex and concave *P-E* loops. a-d) Schematic *P-E* loops for RFE (a), ordinary AFE (b), multi-level-transition AFE (ML-AFE) with reduced loop area (c), and strong AFE (S-AFE) with reduced $\varepsilon_r$ and abrupt AFE-FE transition (d), respectively. e) Comparison of bandgap values and structure motifs between the ordinary AFEs, such as GeS, doped $Bi(Fe, Sm)O_3$, $PbZrO_3$, and wide-$E_g$ $RScO_3$ band insulators. The insets show the antiparallel cationic displacements and antiphase octahedral rotations for $NaNbO_3$, $PbZrO_3$, and $DyScO_3$.

## 2.1. Size-Induced Phase Transition in Crystals

By surveying the structural phase diagrams of AFEs and even ordinary FE phases, for example $PbZrO_3$, $NaNbO_3$, and $BiFeO_3$ [26, 27], we found that the structural phases of $BiFeO_3$ [28], i.e., from the *R3c* to *Pnma* transition driven by high pressure around 10 GPa at ambient temperature (Figure S1), can potentially be replicated to $DyScO_3$ in an inverse manner by changing the physical boundary conditions, e.g., the size and dimension of the sample (Figure 2a). Following our previous research work on $[001]_p$-oriented specimen [18], we started the experiments from preparing $[100]_p$-oriented $DyScO_3$ lamellae crystals by using focused ion beam (FIB) system, where the thickness gradient is deliberately introduced for the following study.

While collecting high-angle annular dark-field (HAADF) STEM images, we found that associated with the presence of moiré fringes, which arise from the interference of scanning grating of the electron beam with periods of atomic lattices [29, 30], the moiré fringe difference suggests occurrence of a phase transition between the left and right regions (Figure 2b). This is corroborated by the fast Fourier transform (FFT) images for the two regions, labelled as Phase 1 and Phase 2 (Figure 2c,d), which are featured by presence and absence of the $(0\ k\ l/2)$ (the miller index $l$ is odd) superstructure reflections, respectively. From the zoom-in HAADF image, one can easily see that the Phase 1 is characterized by antiparallel Dy-atom shifts along $b_p$ axis, which is analogous to the *Pnma* phase of bulk $DyScO_3$. While for the Phase 2, the antiparallel cationic displacements disappear and observation of diagonal Sc-atom shifts in the unit cells indicate formation of a FE phase (Figure 2e and insets).

By fitting the atomic column positions using 2D Gaussian function, our measurement reveals that the Dy-Dy bond angle in Phase 1 is around $7.2° \pm 0.4°$ with respect to the horizontal axis, which gradually reduces as approaching the phase boundary. As crossing the boundary, the cationic displacement orders disappear in Phase 2 and an obvious lattice rotation by $\Delta\theta = -1.6° \pm 0.3°$ can clearly be visualized (Figure 2f and Figure S2). For the lattice parameters, the $c_p$ axes of both phases are almost the same, $c_p = 0.4090 \pm 0.0028$ nm, while the $b_p$ axis is increased from $b_p = 0.4194$ nm in Phase 1 to $b_p = 0.4238$ nm in Phase 2 (Figure 2g). Accordingly, the lattice tetragonality is increased from $b_p/c_p \approx 1.0253$ to 1.0362, both of which are larger than the bulk value of 1.0. These structural changes reveal that the finite specimen thickness around tens of nanometers create a favorable condition for occurrence of a FE rhombohedral-like or monoclinic phase.

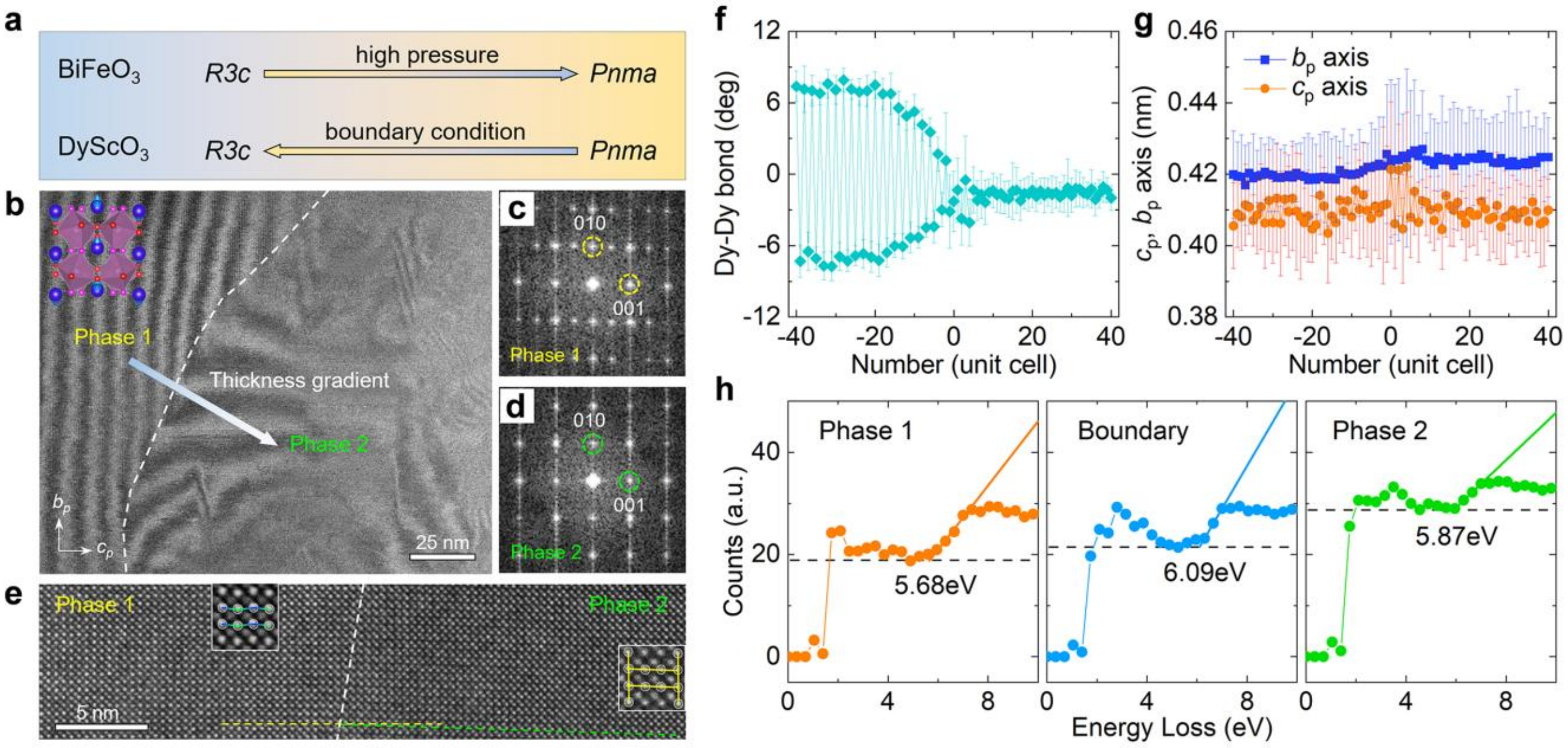

**Figure 2.** Thickness gradient induced structural phase transition. a) The forward *R3c*-to-*Pnma* transition driven by high pressure (~10 GPa) in $BiFeO_3$ and the reverse process potentially driven by physical and electrostatic boundary condition in $DyScO_3$ at room temperature. b-d) HAADF-STEM image of $[100]_p$-oriented $DyScO_3$ lamellae specimen and corresponding fast Fourier transform images indexed based on pseudocubic cubic cell for Phase 1 and Phase 2, respectively. e) Enlarged view of atomic-resolution HAADF image near the phase boundary with illustration of the Dy-Dy bonds (inset). f) Dy-Dy bond angle profile (with respect to the horizontal direction) measured across the phase boundary. g,h) Pseudocubic $c_p$, $b_p$ axes measured across the phase boundary by fitting the column peaks and bandgaps measured by using EELS, respectively.

To evaluate the bandgap of the FE phase, we performed electron energy loss spectroscopy experiments. By removing the zero-loss peak from the valence-loss electron energy loss spectroscopy (EELS) [31, 32], we analyzed three typical regions, i.e., the Phase 1, phase boundary, and Phase 2. By linearly fitting the onset of the spectra before the plateau, the intersection of the fit with the energy-loss axis reveals that the bandgap of Phase 1, phase boundary, and Phase 2 is $E_g$ = 5.68, 6.09, and 5.87 eV, respectively. This indicates that the $DyScO_3$ preserves a wide $E_g$ feature even in the newly formed FE phase (Figure 2h). One point worth noting is that as the lamellae specimen is prepared to be uniformly flat in geometry by FIB, the FE Phase 2 can hardly be generated. This suggests that the annihilation of mechanical constraint plays an important role in generating the spontaneous AFE-FE phase transition (Figure S3).

As is known, the bulk structure of $DyScO_3$ is characterized by two sets of antiparallel Dy shifts along two directions. As projected to the pseudocubic $(100)_p$ plane, the Dy atoms exhibit antiparallel shifts only along the $b_p$ axis and the displacement value is $\delta y_{Dy} = \pm 24.0$ pm against the nearest-neighboring Sc atoms. For clarity, the HAADF and annular bright field (ABF) images are simulated via the multi-slice method for comparison (Figure S4). Referring to this, we measured the atomic positions and mapped the relative displacements of Dy atoms against the reference Sc atoms for Phase 1. Being analogous to the Pb-ion shifts in thin films [33], our statistical analysis reveals that the Dy atoms undergo asymmetric shifts along the $b_p$ axis, with $\delta y_{Dy\text{-}U} \approx 20.3$ pm and $\delta y_{Dy\text{-}D} \approx -28.9$ pm along the upward (U) and downward (D) direction, respectively (Figure 3a-d). Furthermore, an overall leftward shift by $\delta z_{Dy} \approx -7.6$ pm is observed along the $c_p$ direction (Figure 3d). As confirmed by an ABF image, the splitting feature of oxygen columns is largely preserved along the $c_p$-axis direction (Figure 3c). This reveals that as the bulk sample is thinned down to $t \approx 30$ nm (Figure S5), the $DyScO_3$ exhibits a FiE feature by breaking the inversion symmetry.

To elaborate on the symmetry feature of Phase 1, we carried out second-harmonic generation (SHG) experiments [34] on $[100]_p$-oriented $DyScO_3$ lamellae specimen, which has a relatively uniform specimen thickness. The SHG signal indicates the occurrence of a nonpolar-to-polar transition (Figure 3e), which agrees with the inversion symmetry breaking manifested by asymmetric Dy-Dy splitting (Figure 3b,d). By analyzing the anisotropy-dependent scan data, the two-lobe distribution (maxima near ~90° and ~270°) reveals an asymmetric feature of the crystal along this viewing direction. Similarly, the polarization-dependent curves of $\alpha = 0°$ and $\alpha = 90°$, with higher intensity at $\alpha = 90°$, further evidence breaking of the inversion symmetry (Figure 3f,g). Being analogous to the temporal-resolved in-situ study about $PbZrO_3$ [25, 35], these data reveal the occurrence of AFD-FD phase transition in Phase 1 of $DyScO_3$.

For Phase 2, atomic-resolution HAADF image clearly reveals collective polar shifts of Dy atoms relative to Sc atoms along the diagonal direction of the projected pseudocubic unit cells (Figure 3h-j). This feature closes resembles that of the FE-*R3c* phase in $BiFeO_3$ [28]. Consistently, the characteristic signature of the *R3c* phase is corroborated by FFT patterns of the HAADF-STEM images. Specifically, this is manifested by absence of the $(0\ k\ l/2)$ superstructure reflections (Figure 2d), arising from disappearance of the antiparallel Dy-ion displacements [36]. Correspondingly, the diffraction spots of (021), $(02\overline{1})$, $(0\overline{2}1)$ and $(0\overline{2}\overline{1})$ exhibit enhanced intensity. These motifs well agree with the differences observed between simulated FFT patterns of the ideal *R3c* and *Pnma* phases (Figure S6). Given the $b_p \approx c_p$ relationship and an interaxial angle of ~87.4° between the two axes, the structural and polarization features allow us to assign Phase 2 as an *R3c*-like phase.

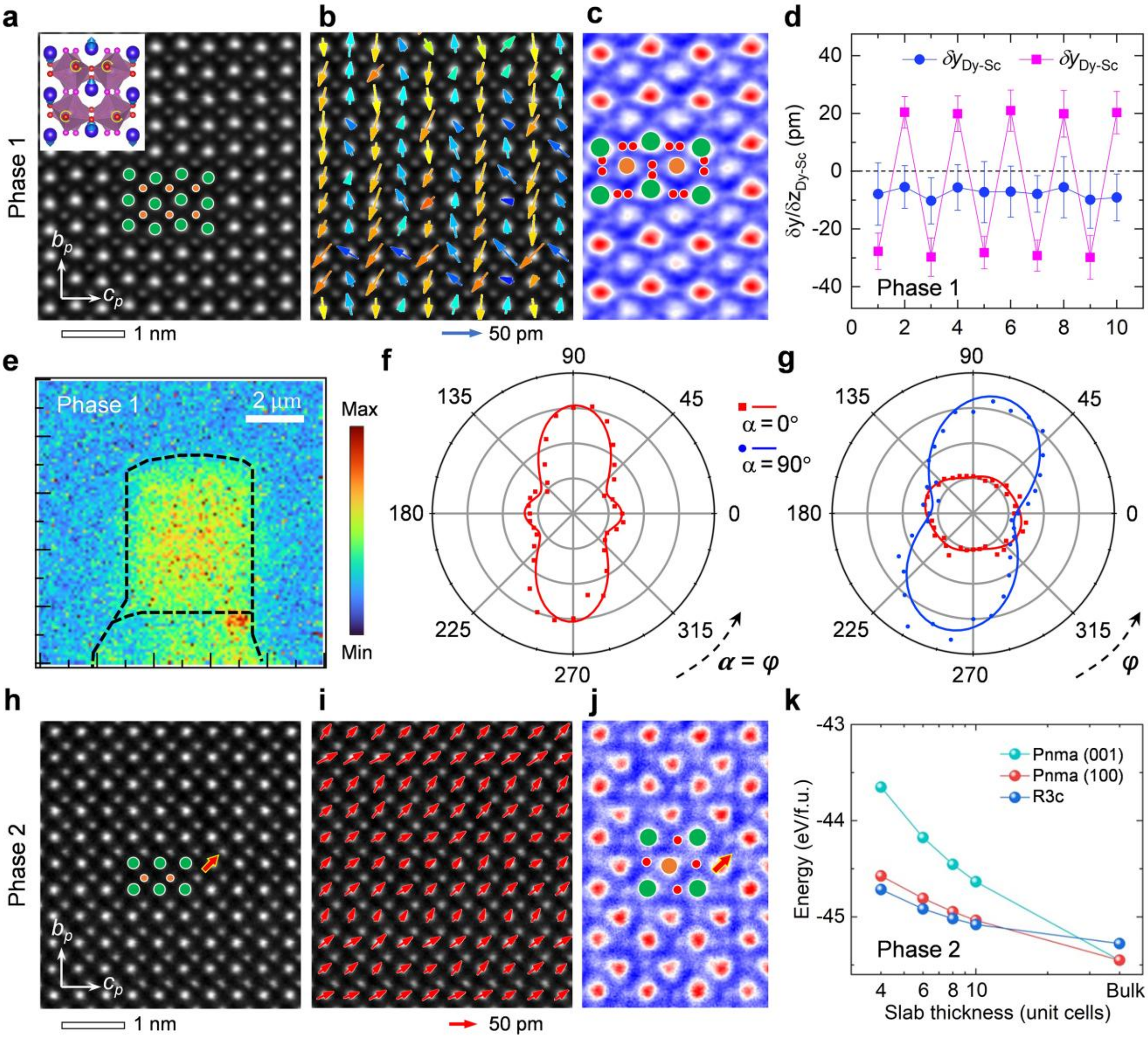

**Figure 3.** Structure and polarity motifs for Phase 1 and Phase 2 of $DyScO_3$ lamellae specimen. a-d) $[100]_p$-oriented atomic-resolution HAADF image of Phase 1 (a), Dy-ion displacement vectors against the reference Sc atoms (b), ABF image (c), and Dy-ion displacement profiles along $y//b_p$ and $z//c_p$ direction as a function of distance along the $c_p$ axis (d), respectively. e-g) SHG intensity map (e), anisotropy scan (f), and polarization dependent scan (g) patterns with data fitting collected from $[100]_p$-oriented $DyScO_3$ lamellae specimen, respectively. The $\varphi$ and $\alpha$ angle denote the polarization direction of the incident and emitted SHG beam, respectively. h-j) Atomic-resolution $[100]_p$-oriented HAADF image of Phase 2 (h), Dy-ion displacement vectors against the reference Sc atoms (i) and corresponding

ABF image (j), respectively. The circles overlaid on (a,c,h,j) are Dy (green), Sc (orange) and O (red). k) First-principles calculated ground state energy of $(100)_p$- and $(001)_p$-plane terminated $DyScO_3$ thin slabs for the *Pnma* and *R3c* phases.

By combining the previous result on $[001]_p$-oriented $DyScO_3$ with the data along $[100]_p$ axis, the *Pnma*-to-*R3c*-like phase transition can be attributed to nanoscale boundary effects. On one hand, the surface charge transfer induces asymmetric Dy-ion displacements and FD octahedral distortion, which breaks the spatial inversion symmetry and stabilizes the polar structure as the specimen is at finite thickness. This scenario is supported by DFT calculations and XPS measurements [18]. On the other hand, the lifting of one-sided mechanical constraint and concomitant lattice relaxation spontaneously facilitate the *Pnma*-to-*R3c*-like transformation (Figure S3a), as corroborated by our STEM and DFT calculation results. Quantitatively, the Dy-ion displacement is $\delta y_{\mathrm{Dy}} \approx 30.0$ pm and $\delta z_{\mathrm{Dy}} \approx 23.7$ pm, yielding a displacement vector of $D_{\mathrm{yz}} \approx 38.2$ pm. Referring to the $P_{yz} = 2.5\ D_{\mathrm{yz}}\ \mu\mathrm{C\ cm^{-2}\ pm^{-1}}$ relationship used for *R3c*-phase $BiFeO_3$ [37], our evaluation yields that $P_{yz} = 112.5\ \mu\mathrm{C\ cm^{-2}}$ for *R3c*-like $DyScO_3$, where $P_{\mathrm{x}} = P_{\mathrm{y}}$ is assumed. As evaluating its polarization by using $P^2 = \kappa\,(c/a - 1)$ by referring to $PbTiO_3$ ($c/a = 1.064$, $P = 87\ \mu\mathrm{C\ cm^{-2}}$) [38], the polarization of *R3c*-like $DyScO_3$ is $P \approx 65.4\ \mu\mathrm{C\ cm^{-2}}$. According to the atomic shifts measured from the ABF image, the polarization is measured as $P_x = P_y = 27.86\ \mu\mathrm{C\ cm^{-2}}$ and $P_z = 49.58\ \mu\mathrm{C\ cm^{-2}}$, which gives rise to an overall polarization of $P = 56.9\ \mu\mathrm{C\ cm^{-2}}$.

To corroborate the experimental results, thin slab models of $DyScO_3$ are constructed for first-principles calculations. One can see that for the orthorhombic *Pnma* phases with either (001) or (100) plane termination, their formation energy monotonically increases with decreasing of the slab thickness. Although the bulk formation energy of the *R3c* phase is higher than that of the *Pnma* phase by 172.3 meV $\mathrm{f.u.}^{-1}$, the former becomes more stable than the latter as the specimen thickness becomes finite at the nanometer scale (Figure 3k). This reveals that the FE *R3c* phase arises from a compromise between lattice distortion energy and electrostatic energy [39, 40]. Consideration of atomic displacements in three dimensions yields that the polarization of the *R3c* phase is $P \approx 51.8\ \mu\mathrm{C\ cm^{-2}}$, where the lattice tetragonality is $b_{\mathrm{p}}/c_{\mathrm{p}} = 1.0$. With respect to the *Pnma* phase, the lattice parameters in the *R3c* phase are expanded by 1.5 ~ 2.0%. Qualitatively, this corroborates the experimental data and unveils that the AFE (*Pnma*) phase of $DyScO_3$ can transform to the FE (*R3c*) phase featured by a huge spontaneous polarization.

## 2.2. Size-Induced Phase Transition in Thin Films

Since the size effect at two dimensions can trigger the AFE-FE phase transition, we naturally wonder whether the inverse-size scaling FE behavior can be validated in thin films. The first-principles calculations reveal that the volume of the FE *R3c* phase is inflated by ~5.4% with respect to the AFE *Pnma* phase (Figure S7), and the $b_p$ axis is expanded by 1.05% as measured from the experiment. This indicates that the tensile-strained substrates will be favorable for growth of the FE *R3c* phase. Therefore, we selected (001)-plane terminated Nb-$SrTiO_3$ as substrates for growth of $DyScO_3$ thin films with thickness at $t$ = 2, 5, 10, 15, and 30 nm using pulsed laser deposition (PLD) system, where the interfacial mismatch strain is in the range of $\varepsilon$ = 0.04 ~ 2.53% given the anisotropic pseudocubic lattice parameters of $DyScO_3$.

By performing atomic force microscopy (AFM) characterization, it is found that the surfaces of the $DyScO_3$ thin films are very flat, denoting high quality of the thin films (Figure S8). On this basis, we carried out piezoresponse force microscopy (PFM) experiments on the thin films at different *DC* voltages with a constant drive amplitude of 1000 mV at a frequency of 330 kHz. By poling square regions along the out-of-plane direction using $\pm$ 7 V voltage, we found that the thinner films ($t < 10$ nm) exhibit robust piezoelectric responses (Figure 4$a_1$-$d_1$). As the film becomes thicker ($t \geq 10$ nm), the PFM amplitude and phase signals can hardly be detected (Figure 4$a_2$-$d_2$). For the $t < 10$ nm thin films, the PFM phase maps collected at the time interval of 20, 40, and 60 min clearly prove persistence of the switchable polarization states, demonstrating ferroelectricity of the $DyScO_3$ thin films (Figure 4$a_3$-$a_5$ and Figure S9).

The inverse-size scaling ferroelectricity is further corroborated by the PFM amplitude and phase loops measured from the thin films, where the hysteretic behaviors are observed to gradually diminish with decreasing of the film thickness (Figure 4$a_6$,$b_3$,$c_3$). The inverse-size scaling law can also be clearly identified from the change of $E_c$ with the film thickness (Figure 4e). By performing HAADF-STEM examination, our study reveals that the 2 nm and 5 nm thick films adopt the distorted *R3c* and FiE-type structural feature, respectively (Figure S10). For the $t \geq 10$ nm thin films, one can naturally foresee that their structures are largely preserved to be AFE due to lattice relaxation with increasing of the film thickness.

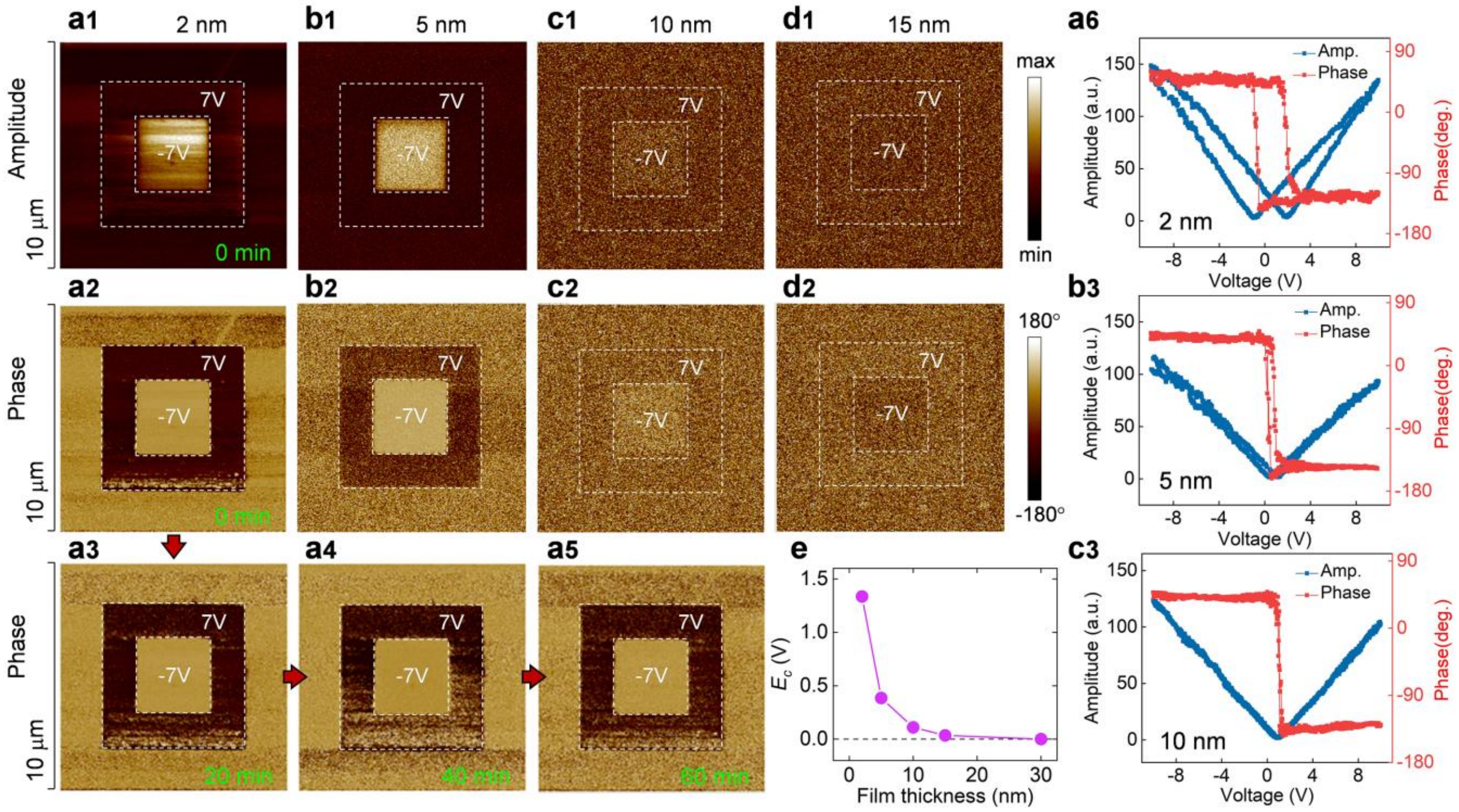

**Figure 4.** Inverse-size scaling ferroelectricity in $DyScO_3$ thin films. $a_1$-$d_1$) Vertical PFM (VPFM) amplitude maps for 2, 5, 10, and 15 nm thin films measured at ± 7 V square regions, respectively. $a_2$-$d_2$) Corresponding VPFM phase maps for 2, 5, 10, and 15 nm thin films, respectively. $a_3$-$a_5$) Polarization retention measured as a function of interval time at 20, 40, and 60 min for the 2 nm thick thin film, respectively. $a_6$,$b_3$,$c_3$) Amplitude and phase hysteresis loops for films with thicknesses of 2, 5, and 10 nm, respectively. e) Film thickness-dependent coercive field ($E_c$) measured from the $DyScO_3$ thin films.

## 2.3. Evaluation of Energy-Storage Performance

According to the relationship of breakdown field $E_b$ with $E_g$, i.e., $E_b = 13.6 \times (E_g/4)$ MV $cm^{-1}$, it is estimated that the maximum $E_b$ is up to 19.7 MV $cm^{-1}$ for the ideally insulating $DyScO_3$ [41]. By mimicking the transition slope in the *P-E* loop of $PbZrO_3$ [42], adopting a relative permittivity $\varepsilon_r \approx 15 \sim 30$ and $P \approx 65.4$ μC $cm^{-2}$, we emulated the *P-E* profile under positive $E$ and evaluated the $U_e$ limit for $DyScO_3$ under the assumption of ideal energy efficiency. Supposing the maximum polarization is reached at $E$ = 3, 5, and 7 MV $cm^{-1}$, our preliminary estimation shows that the maximum theoretical $U_e$ = 138.9, 231.4, and 323.9 J $cm^{-3}$, respectively (Figure S11a,b). If taking the maximumly estimated value of $P$ = 112.5 μC $cm^{-2}$, the energy density will close to be doubled, with $U_e$ = 557.4 J $cm^{-3}$ at 7 MV $cm^{-1}$.

Furthermore, we performed complementary experiments and validation analyses on isostructural $LaScO_3$ (Figure S12, S13), another representative *Pnma*-phase member in the $RScO_3$ family [15], to verify the AFE nature and the energy-storage performance of $DyScO_3$. By doping 15 mol% $BaTiO_3$ into $LaScO_3$, we found that structural disorder and dipole frustration disrupt the long-range antipolar order of $LaScO_3$ (Figure S14), which establishes an $E_c < E_b$ relationship. As a result, the $BaTiO_3$-$LaScO_3$ solid solution exhibits obvious double *P-E* hysteresis loops and distinct phase-switching current peaks (Figure S15), although the *R3c*-like phase only takes a small proportion (< 10%). These results indicate that $DyScO_3$ in the $RScO_3$ family possesses an intrinsic AFE feature. By taking the slope of linear *P-E* loops of pure $LaScO_3$ and the transition slope of $PbZrO_3$, the upper-limit of $U_e$ in $DyScO_3$ is corrected as ~ 299.8 J $cm^{-3}$ at 7 MV $cm^{-1}$ (Figure 5a,b), which is very close to the value of 323.9 J $cm^{-3}$ presented above.

As a comparison, the $U_e$ values of high-performance RFEs, consisting of different compound categories, are compared with the $U_e$ value of $DyScO_3$ reported here (Figure 5c). Essentially, the $U_e$ form a linear relationship with the maximum accessible electric field $E_m$, i.e., $U_e = k \times E_m + U_{e0}$. For the RFEs, the scaling slope coefficient is $k \approx 36.5$ J $cm^{-2}$ $MV^{-1}$ and the convexity-induced energy loss constant is $U_{e0} = -59.0$ J $cm^{-3}$. This includes the solid-solution thin films of $BiFeO_3$-$SrTiO_3$ (BF-ST) [43], BNT-$Ba(Zr_{0.2}Ti_{0.8})O_3$-$Bi_{0.2}Sr_{0.7}TiO_3$ (BNBZT-BST) [44], high-entropy $(Bi_{0.5}Na_{0.5})TiO_3$ (BNT-HE) [45], $Pb(Mg_{1/3}Nb_{2/3})O_3$-$PbTiO_3$ (PMN-PT) [46], etc. Above this baseline, several exceptions exist, e.g., Sm-doped $BiFeO_3$-$BaTiO_3$ (Sm-BFBT) [47] and theoretically proposed (Al,Sc,B)N [48] based on super-PE design, AFE $Pb(Zr,Hf)O_3$-$LaScO_3$ (PZH-LS) [14], and $MoS_2/BaTiO_3/MoS_2$ (2D/BTO/2D) [8]. In sharp contrast, owing to the superior concavity of the *P-E* loops with $U_{e0} \approx 0$, the storage performance of $DyScO_3$ can be much higher than nearly all the reported data. This is evidenced by a scaling slope coefficient of $k \approx 41.2$ J $cm^{-2}$ $MV^{-1}$ for $DyScO_3$, which is 1.13 times of that for the RFEs.

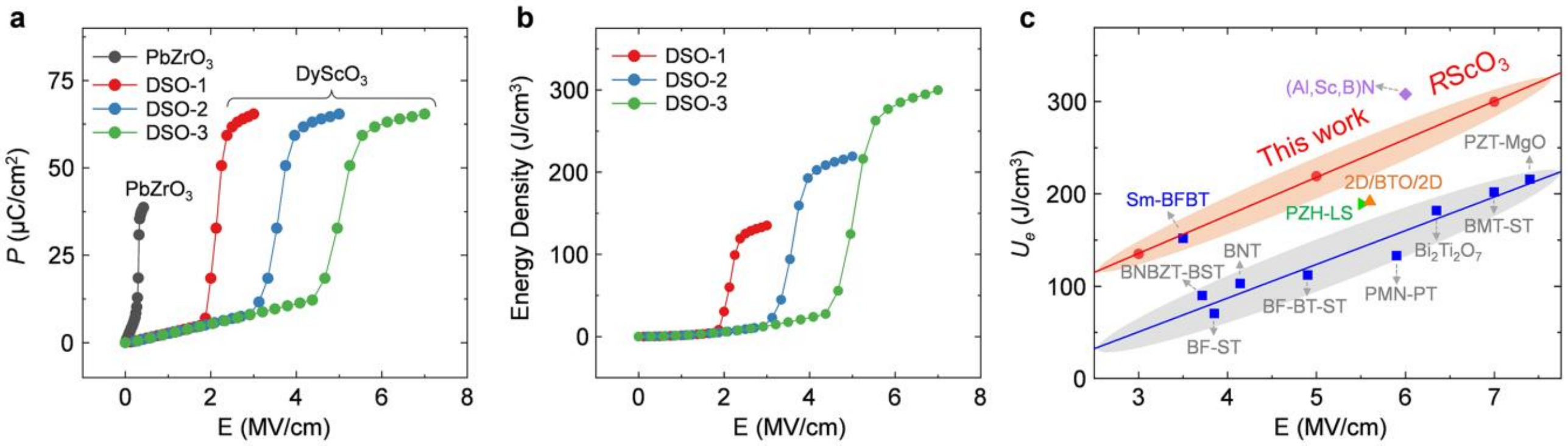

**Figure 5.** Optimized theoretical upper-limit predictions under ideal energy efficiency and insulating performance assumptions: ultrahigh energy-storage density in the scandates. a) Derived *P-E* loops of $DyScO_3$ (at $E_m$ = 3, 5, 7 MV $cm^{-1}$) based on the transition slope of pure $LaScO_3$ and $PbZrO_3$, the $P = (\varepsilon_r\text{-}1)\varepsilon_0 E$ relation, and the maximum $P$ of $DyScO_3$. b) Prediction of the theoretical upper limit of energy storage density for $DyScO_3$ based on (a). c) Comparison on the energy-storage density of band insulator $RScO_3$ at different $E_m$ with other record-high $U_e$ values reported so far, especially the RFE-based thin films, including BF-ST [43], BF-BT-ST [4], BNBZT-BST [44], BNT [45], PMN-PT [46], Sm-BFBT [47], $Bi_2Ti_2O_7$ [6], BMT-ST [5] and other ones such as (Al,Sc,B)N [48], PZT-MgO [9], AFE PZH-LS [14] and $MoS_2/BaTiO_3/MoS_2$ [8].

## 3. Discussion

Our study reveals that the AFE (*Pnma*) to FE (*R3c*) phase transition is triggered by finite specimen thickness at the nanometer scale. In particular, the ground-state AFE character originates from the antiparallel Dy-ion displacements and antiphase octahedral rotations. To examine whether the antiparallel cation displacement is a prerequisite for the AFE-FE phase transition, we grew 2 nm-thick $LaAlO_3$ (space group $R\bar{3}c$) thin film on Nb-$SrTiO_3$ substrate, which is characteristic of antiphase octahedral rotation ($a^-a^-a^-$) only. Our PFM result shows that although the samples exhibit prominent amplitude and phase responses, the hysteretic behaviors are absent in their voltage-dependent loops. This indicates that the FE behavior is absent in $LaAlO_3$ thin films (Figure S16), and the $LaAlO_3$ only undergoes a size-induced AFD-FD transition [49], which is a parent group of the AFE-FE transition [50]. Therefore, the size-induced AFE-FE phase transition in $DyScO_3$ exemplifies a potentially universal route to identify new types of AFEs in perovskite oxides.

With regard to the realization and even optimization of $U_e$ in $DyScO_3$, either in ceramics or thin films, one significant research subject is to lower $E_c$ below the value of $E_b$, which is addressed by the absence of a phase transition in the bulk phase. Therefore, several strategies can be implemented. (1) Doping a single element or a single phase into the scandate system, e.g., Bi or Al elements, $SrTiO_3$ or $BaTiO_3$ with larger $\varepsilon_r$. (2) Carrying out medium- or high-entropy alloying strategy, either at the A site only by mixing equal amount of *R* elements or joint A and B sites. (3) Fabrication of multilayer heterostructures such as $(RScO_3)_m/(ATiO_3)_n$ (A = Pb, Ba, Sr), $TiN/Hf_{0.5}Zr_{0.5}O_2/TiN$ [51], and 2D-$MoS_2/RScO_3$/2D-$MoS_2$ [8]. The overall purpose is to lower the threshold condition, i.e., the critical specimen thickness and $E_c$, for the occurrence of *Pnma-R3c* phase transition by frustrating the antipolar order of the cations, mediating the $E_c \sim E_b$ and $\varepsilon_r \sim P_m$ relationships, and improving the $U_e$ and $\eta$.

## 4. Conclusion

In summary, our study reveals that the wide-$E_g$ $DyScO_3$ may undergo a size-induced AFE-FE phase transition. Associated with annihilation of Dy-ion antiparallel displacements, the FE phase is characteristic of *R3c*-like structural motifs with ultra-large spontaneous polarization. Benefitting from the intrinsically low permittivity and huge polarization jump, our investigation indicates that $DyScO_3$ is promising for achieving ultrahigh energy-storage density, with $U_e \approx 299.8$ J $cm^{-3}$ at 7 MV $cm^{-1}$, a value that far outperforms most state-of-the-art RFEs. Given the nearly identical crystal and electronic structures, our results point out that the $RScO_3$ (*R* = La-Dy) family can be regarded as a new type AFE. Therefore, distinct from the narrow-$E_g$ AFEs such as $NaNbO_3$, $AgNbO_3$ and $PbZrO_3$, the wide-$E_g$ $RScO_3$ serves as an ideal platform to optimize the energy-storage performance, e.g., via the high-entropy alloying [6], antipolar order frustration by phase doping [14] and superlattice heteroepitaxy [52]. In parallel, its inverse size-scaling FE behavior provides new opportunities for designing miniaturized devices, e.g., FE information storage units and even piezoelectric transducers.

# 5. Experimental Section

Sample Preparation: The lamella specimens of $DyScO_3$ crystals (HF-Kejing, China) with different crystallographic orientations were cut by using FEI Helios Nanolab S400 FIB-SEM system, which were then milled down by using Ga-ion operated at a voltage reducing from 30 kV to 5 kV and the ionic beam current reducing from 2.8 nA to 90 pA. Following this, the NanoMill (Model 1040) system operated at 500 V was used to further mill down the specimen thickness from both sides and remove the surface contamination.

Thin Film Growth: The $DyScO_3$ thin films were epitaxially grown on $SrTiO_3$ single-crystal substrates by pulsed laser deposition (PLD). A $DyScO_3$ single-crystal target with dimensions of 10 mm × 10 mm was employed during deposition, with the substrate heating rate controlled at 20 ℃/min. The growth conditions were set to a substrate temperature of 700 ℃ and an oxygen partial pressure of 13.3 Pa. After deposition, the samples were annealed at 500 ℃ under a high oxygen pressure of 300 mbar for 10 min to improve the crystallinity and surface morphology of the films. The laser parameters were an energy density of 2 $J/cm^2$ and a repetition rate of 5 Hz.

Preparation of Modified $LaScO_3$: Based on the chemical composition of $xBaTiO_3$-(1-$x$)$LaScO_3$ ($x$ = 0.03, 0.06, 0.09, 0.15, 0.30) denoted as $x$BTO-(1-$x$)LSO, the high-purity chemicals including $BaCO_3$ (99.0%), $TiO_2$ (99.0%), $La_2O_3$ (99.99%) and $Sc_2O_3$ (99.9%) were selected for the preparation of powders required for the $x$BTO-(1-$x$)LSO via the conventional solid-state reaction. The raw powders were weighed according to stoichiometric proportions and milled. The obtained slurry was then dried and calcined at 950 ℃ for 6 hours. After cooling to room temperature, it is further ground. Polyvinyl alcohol (PVA, 5 wt%) binder was introduced during the secondary grinding step. Then, under a pressure of 200-300 MPa, it was pressed into a pellet with a thickness of approximately 1 mm and a diameter of approximately 8 mm. Finally, the pellets were sintered in air at 1600℃ for 12 hours, resulting in dense $x$BTO-(1-$x$)LSO ceramics. Transmission electron microscopy (TEM) specimens were prepared by mechanical polishing followed by Ar ion-beam milling.

Scanning Transmission Electron Microscopy: The STEM experiments were performed on a JEOL F200 microscope for sample quality examination and on a JEOL ARM 60-300 microscope, equipped with double Cs-correctors and operated at 300 kV, for atomic-resolution data acquisition. The HAADF and ABF images were collected in an annular range of 70~200 mrad and 12~24 mrad, respectively. Two-dimensional Gaussian fitting to atomic positions were performed on the basis of maximum likelihood estimation method to quantify the relative atomic displacements. Structure modelling and image simulation were carried out using the CrystalKit-MacTempas software package.

Second Harmonic Generation: The SHG experiment was performed with a home-made SHG microscope. The incident laser was sourced from a Ti: sapphire mode-locking femtosecond laser (MaiTai SP, Spectra-Physics), producing 35 fs pulses at an 80 MHz repetition rate with a central wavelength of 800 nm. The laser beam, focused to a spot diameter of approximately 1 μm, was directed onto the sample in a normal-incidence geometry using a 50× objective lens (numerical aperture, NA = 0.55). The back-scattered SHG signal was collected and detected with a Hamamatsu photomultiplier tube. The focused position was scanned by a pair of galvanometers to collect the SHG microscopy images. The scan rate was set to be 2 μm $s^{-1}$ (50 ms per pixel).

Piezoresponse Force Microscopy: The PFM measurements were carried out on a Bruker Dimension FastScan AFM system equipped with a Faraday shielding box, operated at room temperature. Conductive Co/Cr-coated silicon cantilevers (Model: MESP-RC-V2, nominal resonance frequency = 150 kHz, force constant ≈ 5 $N·m^{-1}$) were used. All tests adopted the resonance tracking mode, and the optimized working resonant frequency was locked at 330 kHz after systematic frequency sweep (50-700 kHz). High resonant frequency effectively separates intrinsic piezoelectric response from low-frequency electrostatic force and ionic migration signals. A fixed AC driving voltage of 1000 mV was applied, and a DC poling voltage of ±7 V was used for domain writing, with the DC sweeping frequency set to 0.5 Hz. To minimize artifacts: (1) The probe was calibrated; moderate constant contact force (15 nN) was applied to avoid surface damage and tip-induced local phase transition. (2) KPFM was conducted prior to PFM to compensate for contact potential difference (CPD). (3) The whole system was fully grounded to eliminate external electrostatic and electromagnetic interference. All samples underwent thorough ultraviolet cleaning prior to removing surface-trapped charges and adsorbates.

*P-E* Loop and Ferroelectric Property Measurement: To evaluate the electrical properties of the material, the samples were coated with silver paste on both sides and then baked at 800 °C for 30 min to form ohmic electrodes. The polarization–electric field hysteresis (*P-E*) loops were measured using a ferroelectric test system (Radiant Precision Multiferroic II, USA). *P-E*/*I-E* characterizations were conducted with a triangular bipolar waveform. The electric field was cyclically swept between $\pm E_{\text{max}}$ at a fixed sweep rate.

First-Principles Calculations: First-principles calculations were performed within the density functional theory (DFT) formalism using the projector augmented wave (PAW) method as implemented in the Vienna Ab initio Simulation Package (VASP) [53, 54]. The outermost valence electrons of each species were explicitly considered in the calculations whereas their innermost, closed-shell core electrons were treated at the PAW level. The orbitals of $5p^6 5d^1 6s^2$, $3d^1 4s^2$, and $2s^2 2p^4$ were explicitly treated as valence electrons for Dy, Sc, and O, respectively [17]. The generalized gradient approximation (GGA) Perdew-Burke-Ernzerhof (PBE) exchange-correlation functional was employed in the modified form for solids (PBEsol) along with a plane wave cutoff energy of 500 eV [55, 56]. The bulk $DyScO_3$ structures (space groups: *Pbnm* and *R3c*) were relaxed with 40-atom 2×2×2 supercells in terms of 5-atom perovskite unit cells, and a 4 × 4 × 4 Monkhorst-Pack k-point mesh was used to relax the structures. For the *Pnma* and *R3c* freestanding structures, we employed 2×2×2, 4×2×2, 6×2×2, and 10×2×2 slabs with the *x*-axis taken as the surface normal. A vacuum of 16 Å was introduced along the *x* direction to minimize interactions between periodic images. For slabs, 1 × 4 × 4 Monkhorst-Pack *k*-point mesh was used and the structures were relaxed with fixed box dimensions along *x*. The electrical polarizations were calculated based on the nominal charges and atomic displacements with respect to the high-symmetry phase.

## Supporting Information

Supporting Information is available from the Wiley Online Library or from the author.

## Acknowledgements

This work was supported by the National High-Level Youth Talents Program (Grant Nos. 0040/X2450224, 0040/K2923004), the Xiamen Natural Science Foundation Program (Grant No. 3502Z202573024), the National Natural Science Foundation of China program (Grant No. 52573256), the Xiamen Major Science and Technology Program (Grand No. 3502Z20261015), and the State Key

Laboratory of Vaccines for Infectious Diseases of Xiang An Biomedicine Laboratory (Grant No. 2024XAKJ0100006).

## Conflict of Interest

The authors declare no conflict of interest.

## Author contributions

X.-K.W. conceived the idea and coordinated the study. Z.L. and F.L. characterized the single-crystal and thin film samples and analyzed the microscopy data, respectively. Y.W. performed PFM experiments. H.D. grew the thin films under the supervision of K.H.L.Z.. D.C. contributed to thin-film growth as well. X.M. performed the first-principles calculations under the guidance of B.X. X.-K.W. wrote the manuscript, all authors discussed the results and revised the manuscript.

## Data Availability Statement

The data that support the findings of this study are available from the corresponding author upon reasonable request.

## Data and Materials Availability

All data needed to evaluate the conclusions in the paper are present in the paper and/or the Supplementary Materials.

Supporting Information

# Evidence for Size-Induced Ferroelectricity in Antiferroelectric $DyScO_3$

*Zhiyao Liang,[#] Yi Wang,[#] Hongwei Dai,[#] Xue Ma, Feng Liu, Deyang Chen, Bin Xu, Kelvin Hong-Liang Zhang,* Xian-Kui Wei**

Z. Liang, Y. Wang, H. Dai, F. Liu, K. H.-L. Zhang, X.-K. Wei

College of Chemistry and Chemical Engineering, Xiamen University, Xiamen 361005, China

Email: xkwei@xmu.edu.cn, kelvinzhang@xmu.edu.cn

X. Ma, B. Xu

Jiangsu Key Laboratory of Frontier Material Physics and Devices

School of Physical Science and Technology

Soochow University

Suzhou 215006, China

D. Chen

Guangdong Provincial Key Laboratory of Optical Information Materials and Technology, and Institute for Advanced Materials

South China Academy of Advanced Optoelectronics

South China Normal University

Guangzhou 510006, China

X.-K. Wei

[4]Innovation Laboratory for Sciences and Technologies of Energy Materials of Fujian Province (IKKEM)

Xiamen 361005, China

#These authors contribute equally to this work.

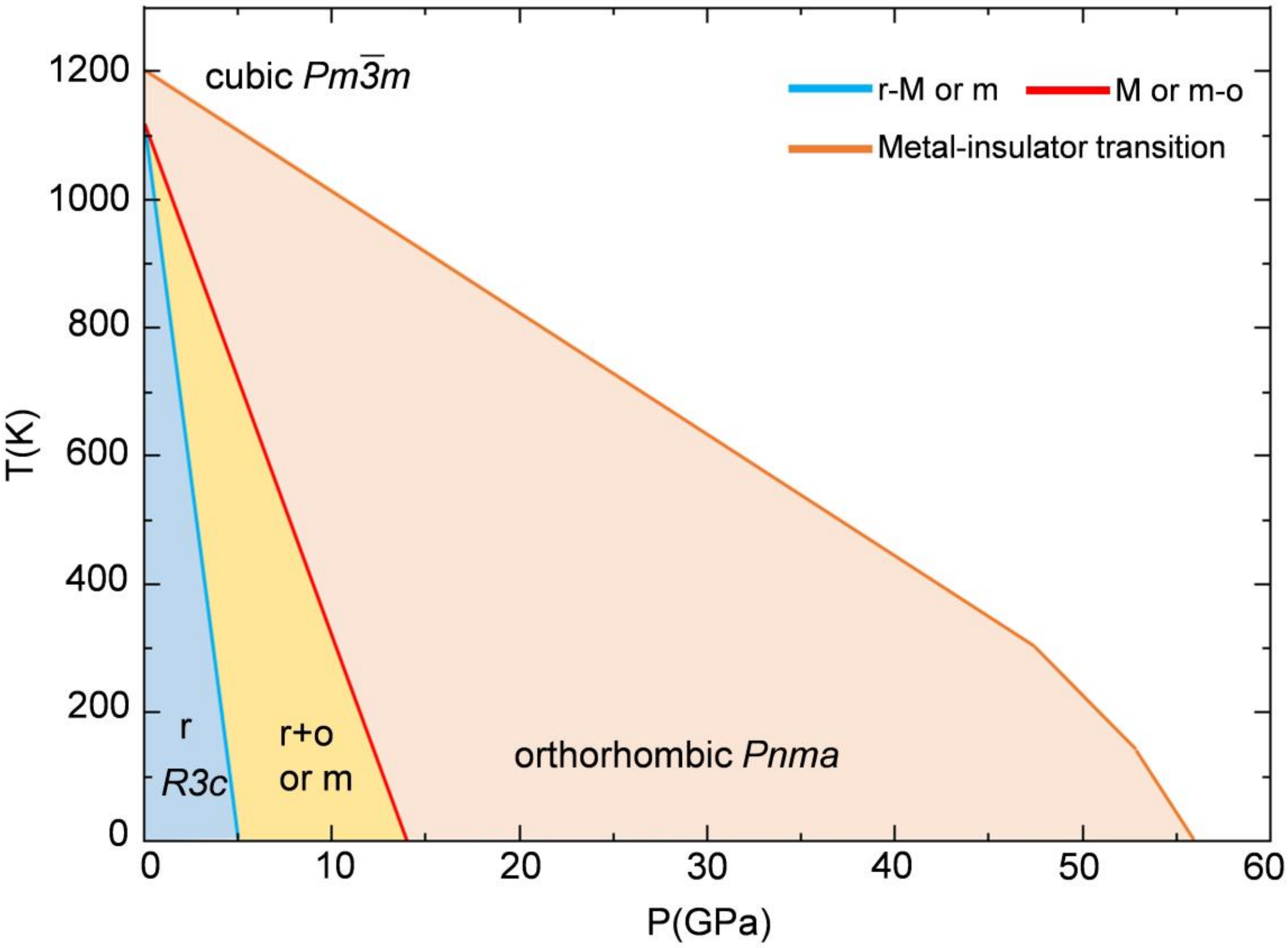

**Figure S1.** The phase diagram of $BiFeO_3$. A schematic pressure–temperature phase diagram of $BiFeO_3$, adapted from the earlier work by Catalan [1]. The ground state of $BiFeO_3$ is rhombohedral (r); with increasing pressure, the material undergoes a phase transition to either a monoclinic (m) phase or a rhombohedral–orthorhombic (r+o) coexistence phase, followed by a transformation to the orthorhombic phase, and eventually to the cubic phase. The M represents the mixed phase.

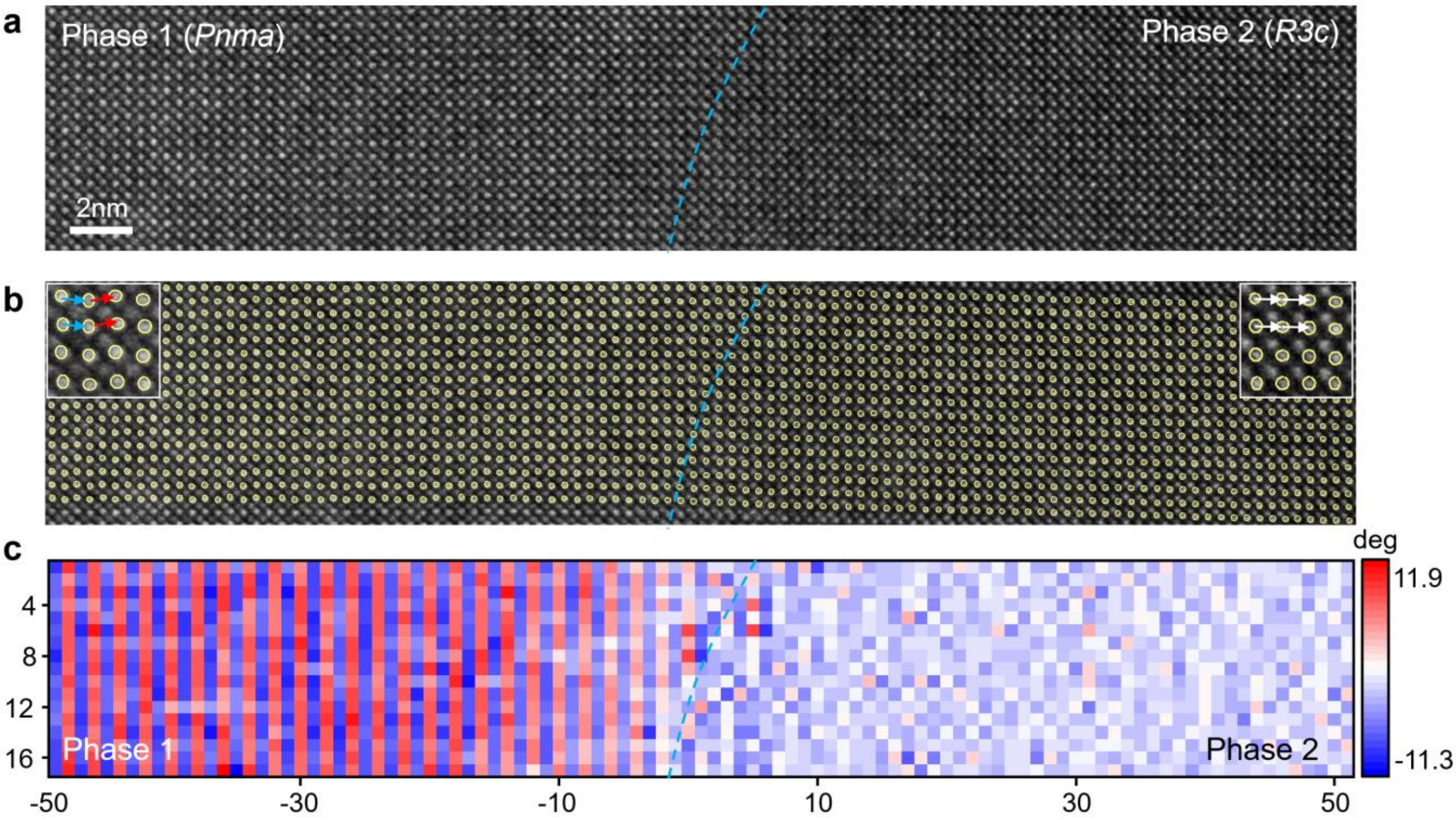

**Figure S2.** Map data of lattice rotation. a) Enlarged atomic-resolution HAADF image of the phase boundary region containing both Phase 1 and Phase 2. b) The same image as (a), with Dy atoms highlighted by yellow circles and overlaid with Phase 1 and Phase 2 schematic illustrations indicating lattice rotation directions derived from Dy–Dy atomic rotation—where the rows in the illustrations represent Dy–Dy rotation angles, and the color denotes rotation direction. c) The lattice rotation mapping data obtained from (a) and (b). In Phase 1, the lattice rotation angles exhibit a distinct alternating pattern along the vertical direction; this characteristic disappears rapidly upon crossing the phase boundary into Phase 2. The blue dashed lines in the figure represent the approximate boundary between Phase 1 and Phase 2.

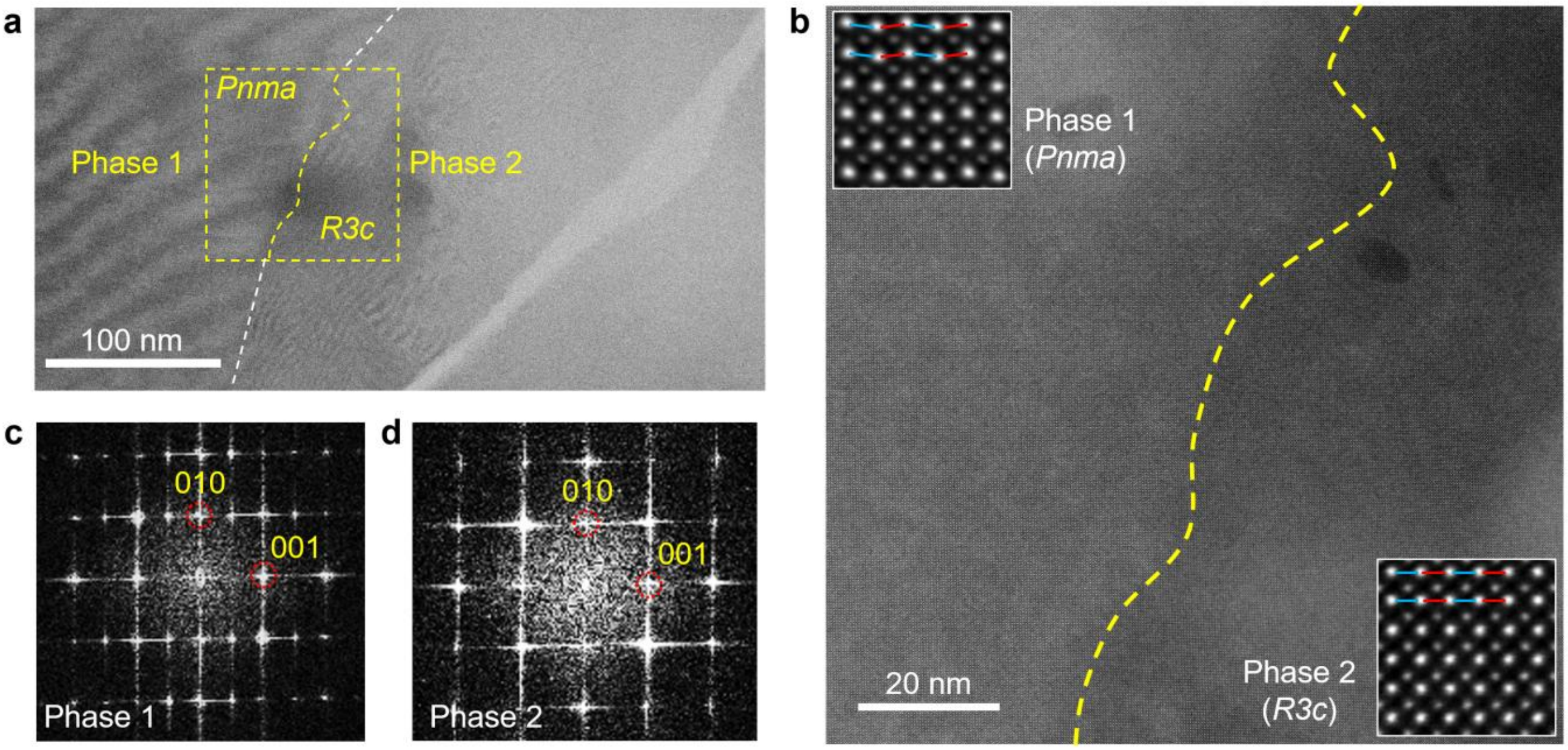

**Figure S3.** Uniform $DyScO_3$ lamellae specimen without the R3c phase, low and high mag STEM data. a) Low-magnification ABF image of the $DyScO_3$ lamellae specimen prepared by FIB. b) The enlarged HAADF image of the region marked by the yellow box in (a). The yellow dashed line in (a and b) represents the approximate boundary between Phase 1 and Phase 2. And the white dashed line in (a) represents the possible extension direction of the phase boundary. The enlarged atomic-resolution HAADF image with illustration of the Dy-Dy bonds (inset) shows the significant lattice rotation feature of Phase 1 and Phase 2. c,d) The corresponding fast Fourier transform images indexed based on image of Phase 1 (c) and Phase 2 (d), respectively. It is obvious from the (a) that the Phase 1 adjacent to the uniform $DyScO_3$ lamellae, while Phase 2 is located near the thinner side.

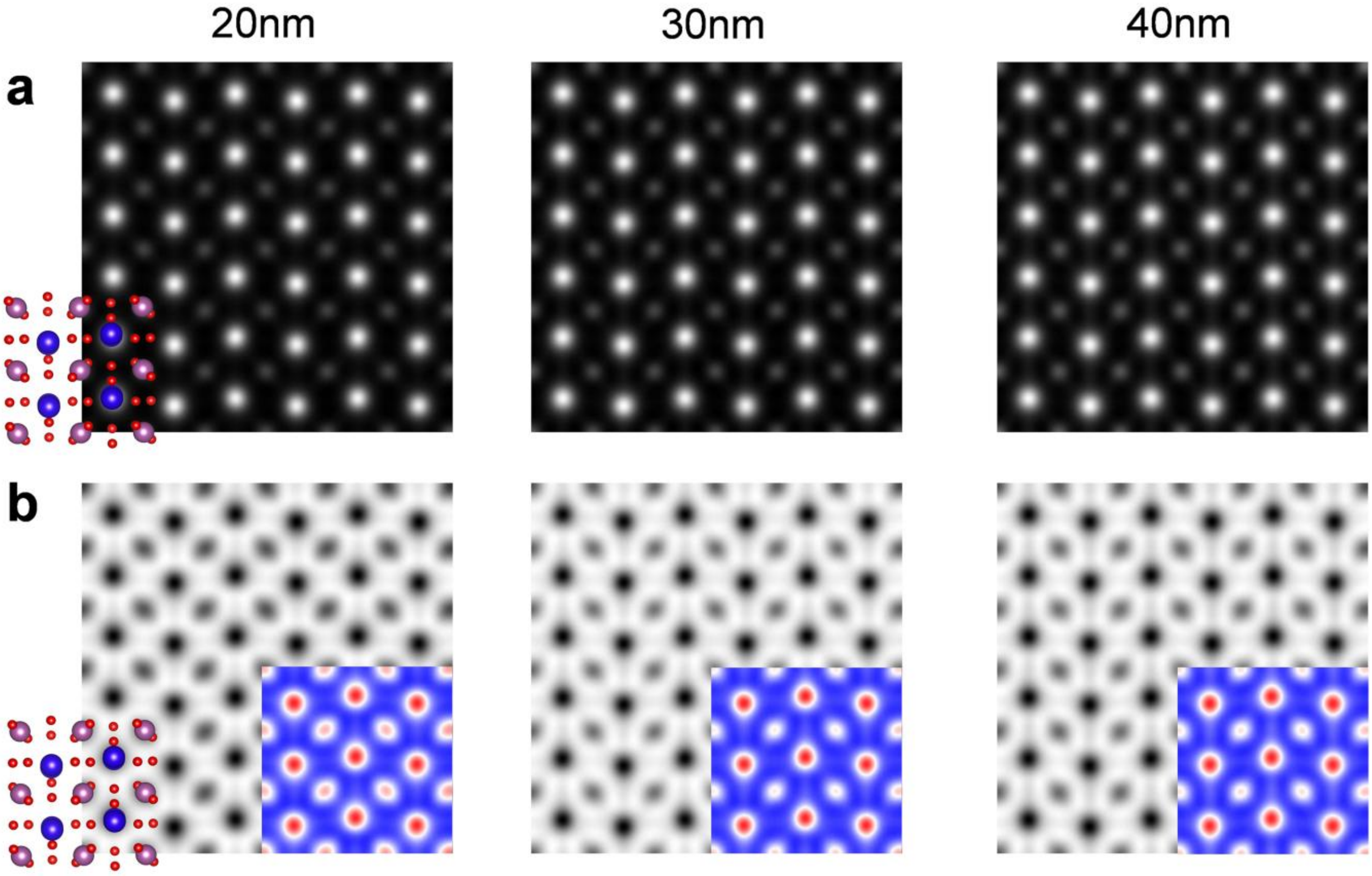

**Figure S4.** Schematic crystal structure and simulated HAADF and ABF images of [100]-oriented $DyScO_3$ (*Pnma*). a,b) The simulated HAADF-STEM (a) and ABF-STEM (b) images of $DyScO_3$ along $[100]_p$ direction with the thickness of 20 nm, 30 nm, and 40 nm, respectively. The insets show the corresponding red–blue pseudocolor maps to clearly visualize the line-type contrast of oxygen. The circles overlaid on the images denote Dy (blue), Sc (purple) and O (red).

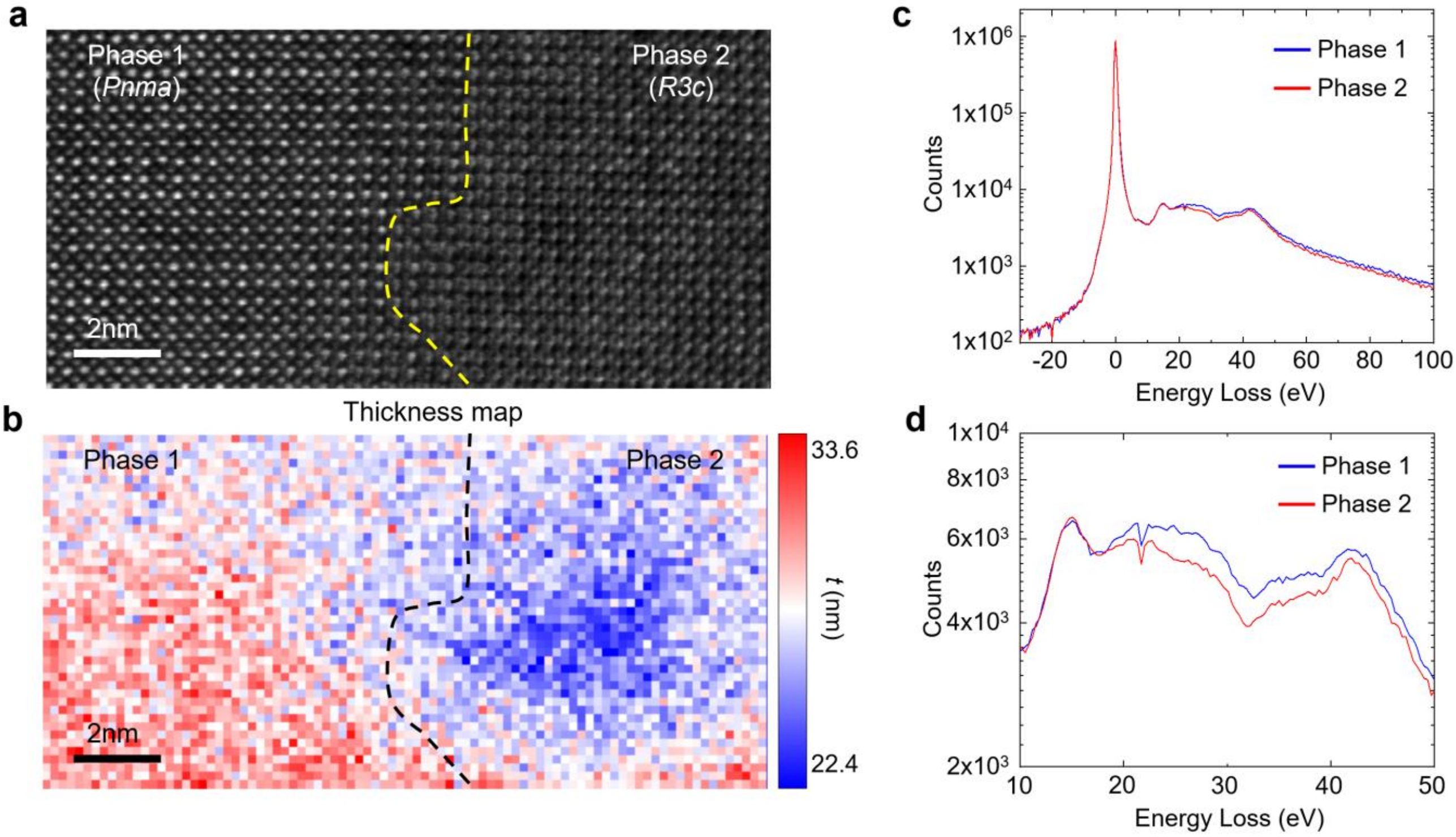

**Figure S5.** Thickness determination by EELS. a) The atomic-resolution ADF image of Phase 1 and Phase 2. The yellow dashed line in (a) represents the approximate boundary between Phase 1 and Phase 2. b) The EELS thickness map obtained simultaneously with (a). The white dashed line in (b) represents the approximate boundary between Phase 1 and Phase 2. c) The corresponding single EELS spectrums for Phase 1 and Phase 2. d) The local magnified view of the region near the EELS plasmon peak in (c). The counts were statistically analyzed on a logarithmic scale. Based on the $t/\lambda$ value derived from the EELS spectrums, the average thickness of whole region, Phase 1 and Phase 2 is determined to be ~ 25.8 nm, ~26.7nm and ~25.0nm.

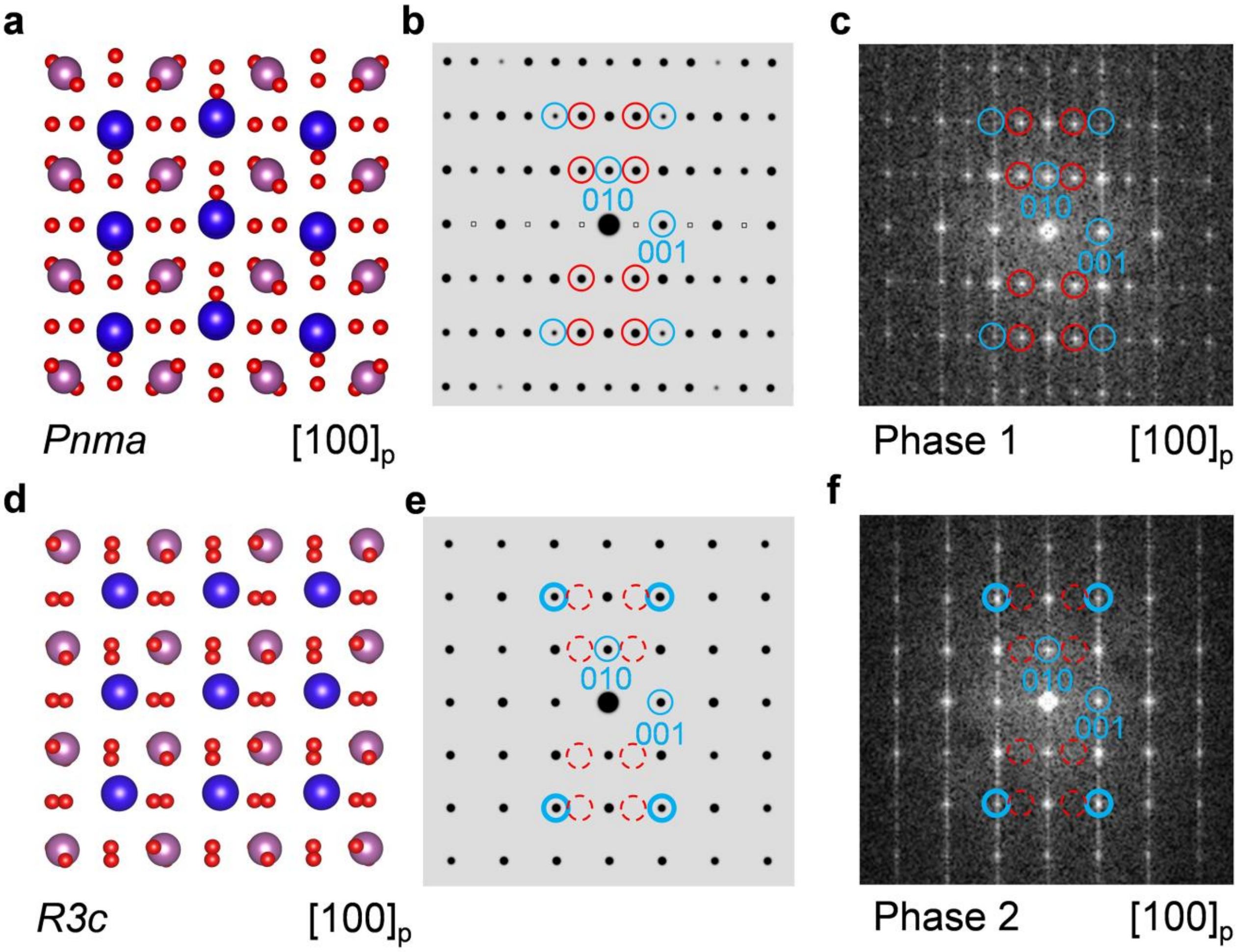

**Figure S6.** Structure models and simulated diffraction patterns of $[100]_p$-oriented $DyScO_3$ for the *Pnma* and *R3c* phases. a,b,d,e) Atomic structure and corresponding simulated diffraction pattern for the *Pnma* phase (a,b) and *R3c* phase (d,e), respectively. c,f) The FFT images correspond to Phase 1 (distorted *Pnma*) (c) and Phase 2 (*R3c-like*) (f), respectively. The central blue circles in the FFT represent the [001] and [010] diffraction spots. The solid and dashed red circles indicate the emergence and vanishing of $(0, k, l/2)$ superstructure reflections (Miller index $l$ = odd). The ordinary and bold blue circles show the original and enhanced $(021)$, $(02\bar{1})$, $(0\bar{2}1)$ and $(0\bar{2}\bar{1})$ diffraction spots. The spheres in atomic structures are Dy (blue), Sc (purple), and O (red).

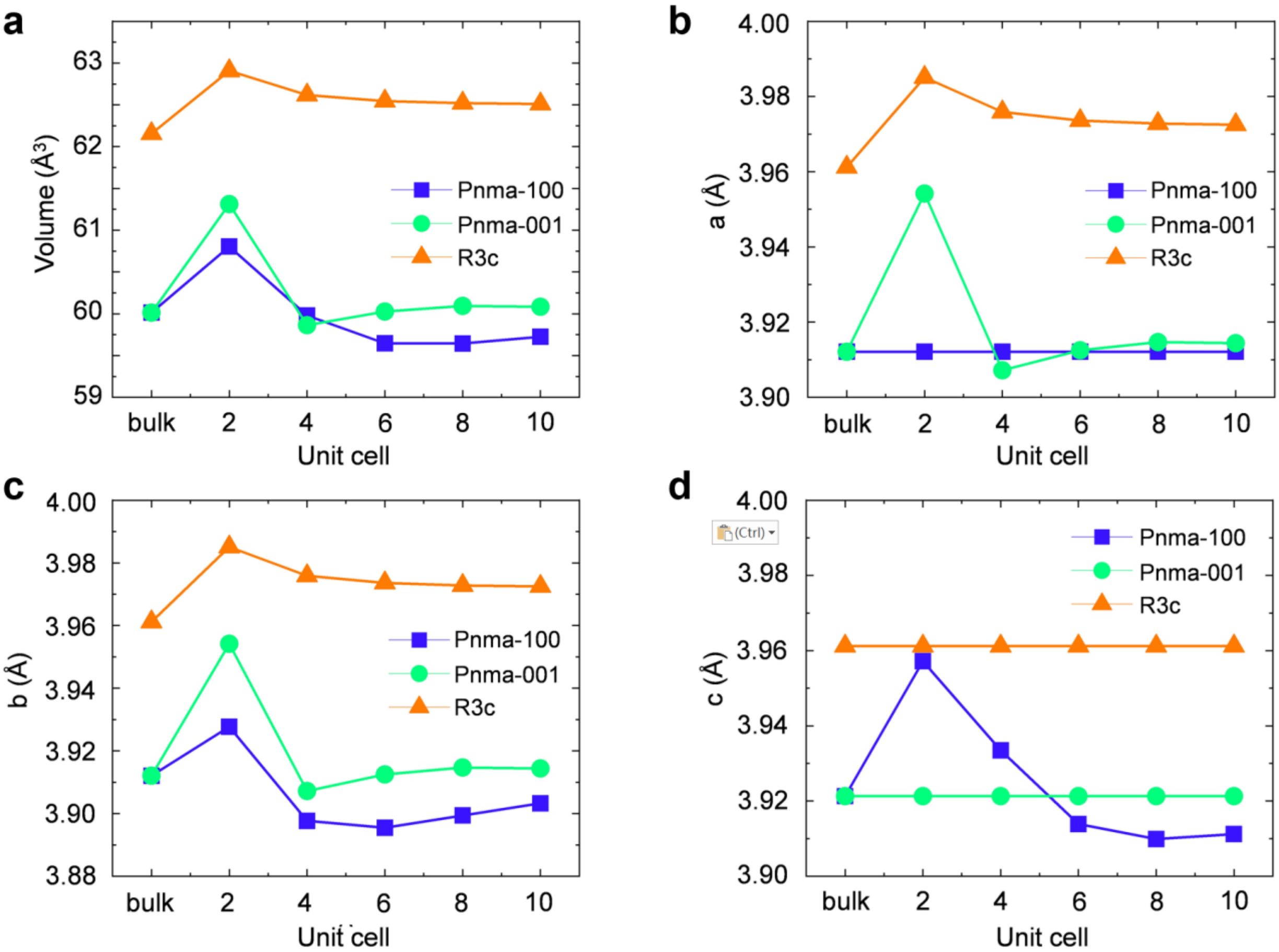

**Figure S7.** The DFT lattice parameters of $DyScO_3$. a-d**)** The unit-cell volume (a), lattice parameter $a$ (b), lattice parameter $b$ (c), and lattice parameter $c$ (d) calculated by the first-principles calculations. The results reveal that the volume and lattice parameters of FE *R3c* phase is inflated with respect to the AFE *Pnma* phase.

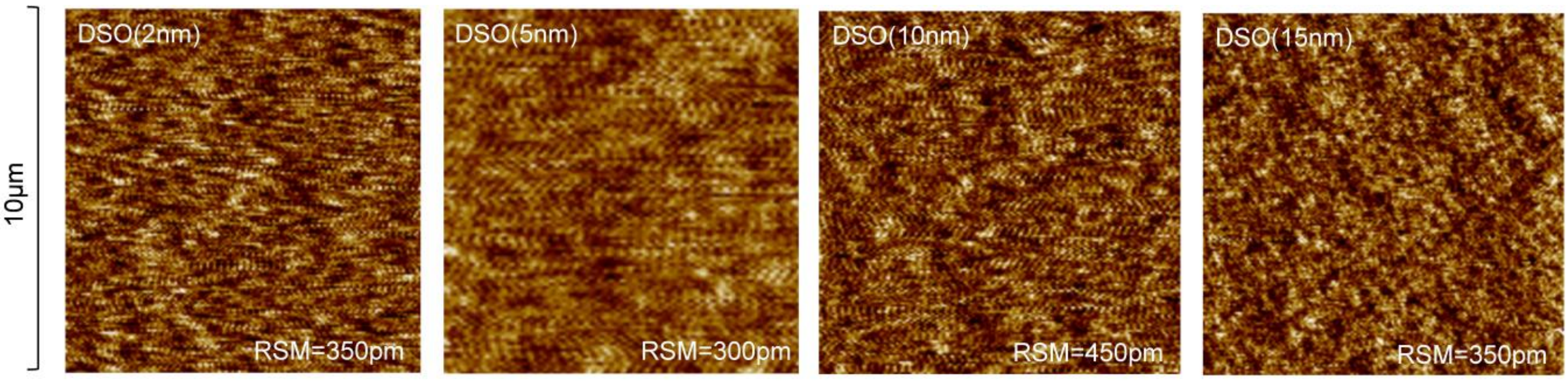

**Figure S8.** AFM topography of $DyScO_3$ films at different thickness, $t$ = 2nm, 5nm, 10nm and 15nm. The surface flatness, with a root-mean-square (RMS) roughness in the range of only 0.3–0.45 nm demonstrates the uniformity and high quality of the thin films.

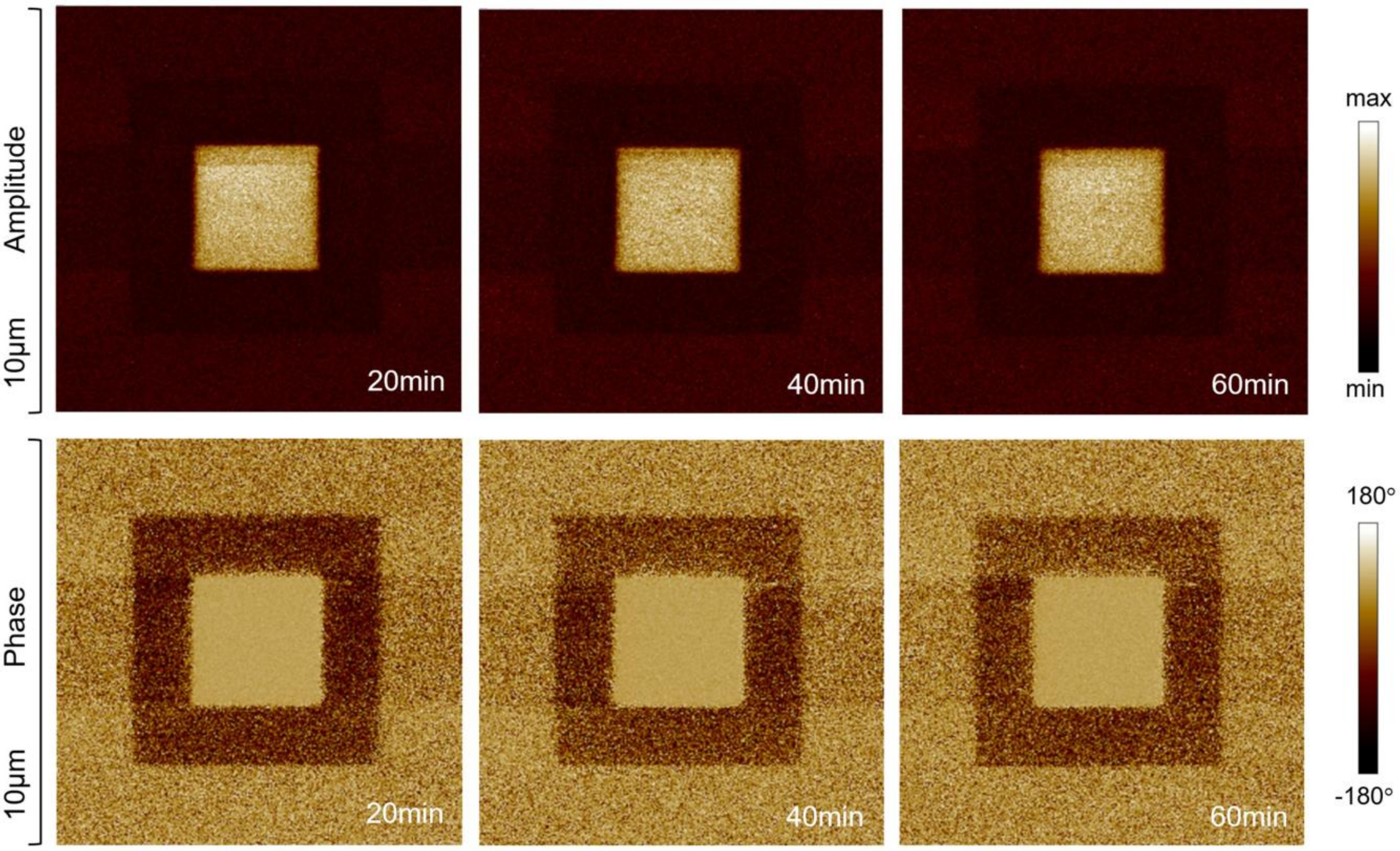

**Figure S9.** Polarization retention measured as a function of interval time at 20, 40 and 60 min for the 5 nm thick thin film, respectively. The switchable domain polarization orientation and retention verify the ideal ferroelectric nature of the $DyScO_3$ thin films.

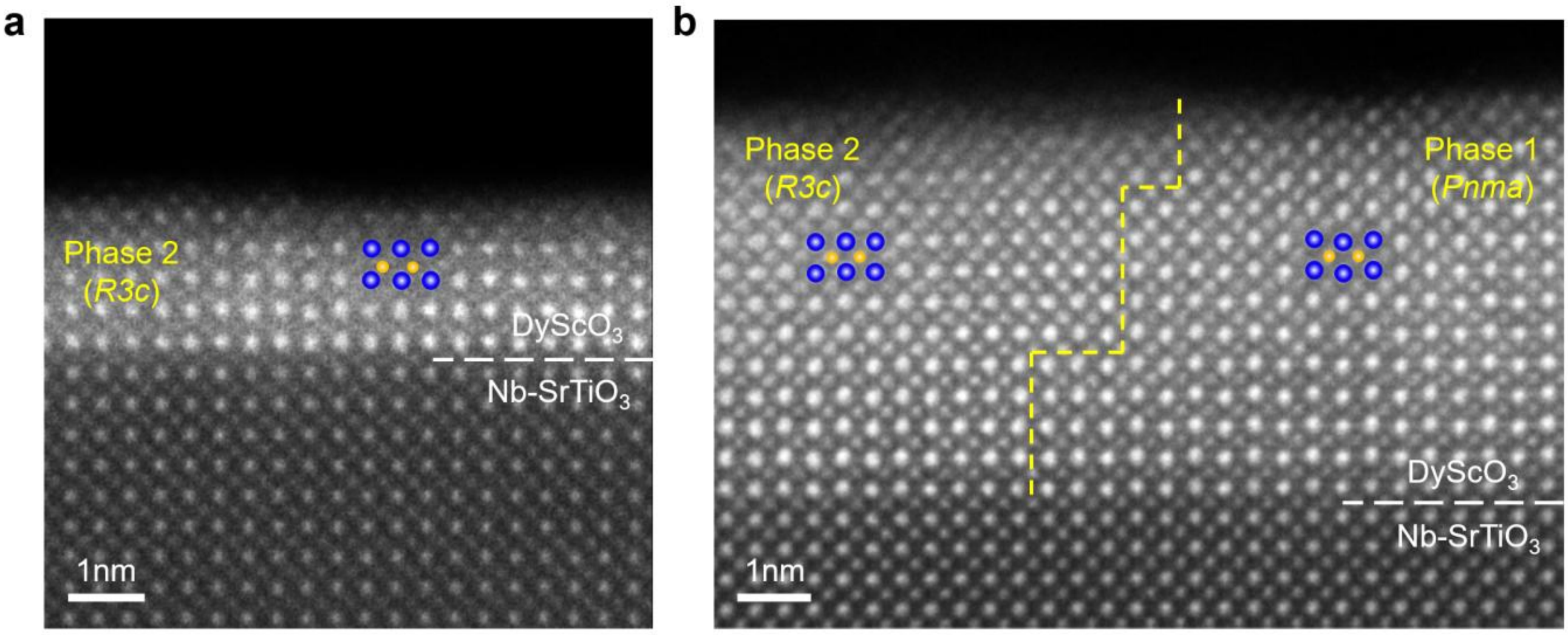

**Figure S10.** HAADF-STEM images for 2 and 5 nm thick film. a,b) Atomic-resolution $[100]_p$-oriented HAADF-STEM images of 2 nm (a) and 5 nm (b) $DyScO_3$ films with the substrate of Nb-$SrTiO_3$. The circles overlaid on the images denote Dy (blue) and Sc (orange). Based on the HAADF images of $DyScO_3$ film, the 2 nm thick films adopt the *R3c*-like structural feature, whereas the 5 nm thick films possess a mixed phase structure combining both the *R3c*-like phase and FiE-type phase.

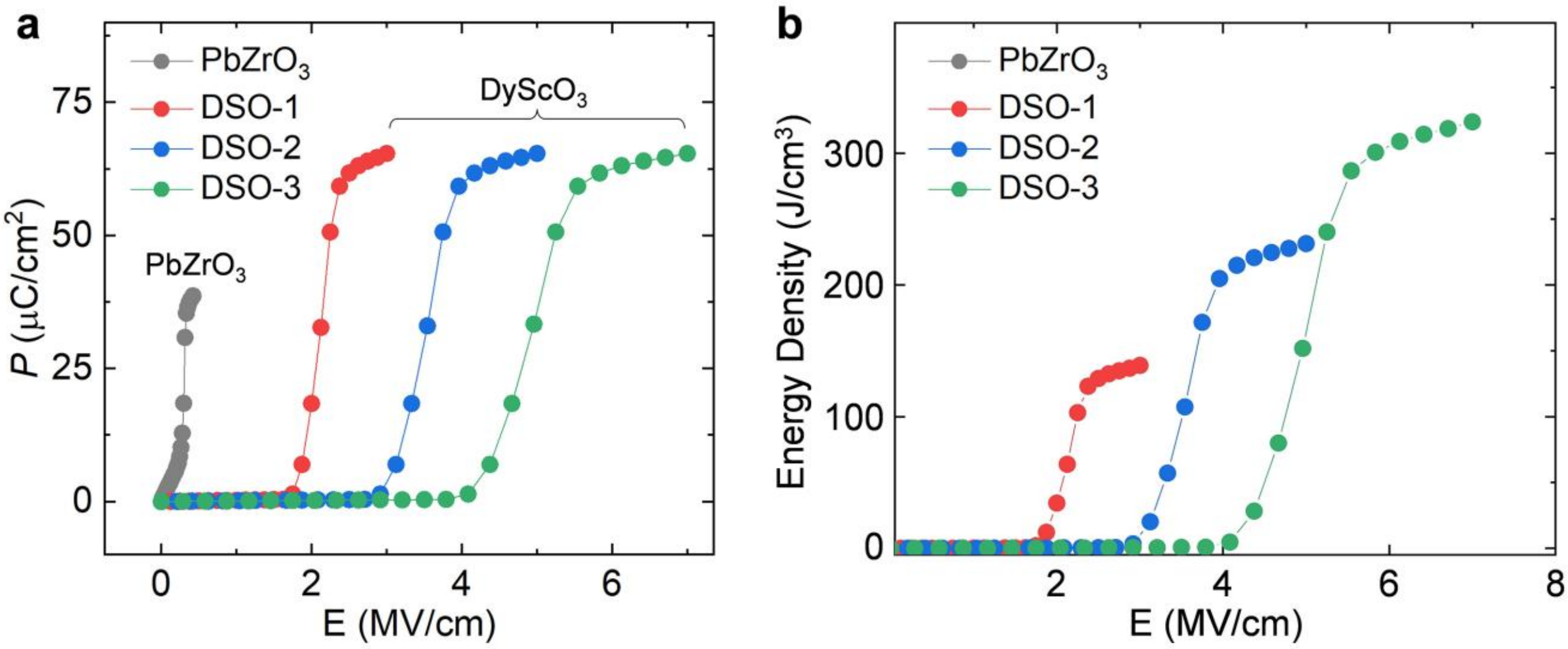

**Figure S11.** Theoretical upper-limit predictions under ideal energy efficiency and insulating performance assumptions: ultrahigh energy-storage density in the scandates. a) Derived *P-E* loops of $DyScO_3$ (at $E_m$ = 3, 5, 7 MV $cm^{-1}$) based on the transition slope of $PbZrO_3$, the $P = (\varepsilon_r\text{-}1)\varepsilon_0 E$ relation and the maximum $P$ of $DyScO_3$. b) Prediction of the theoretical upper limit of energy storage density for $DyScO_3$ based on (a).

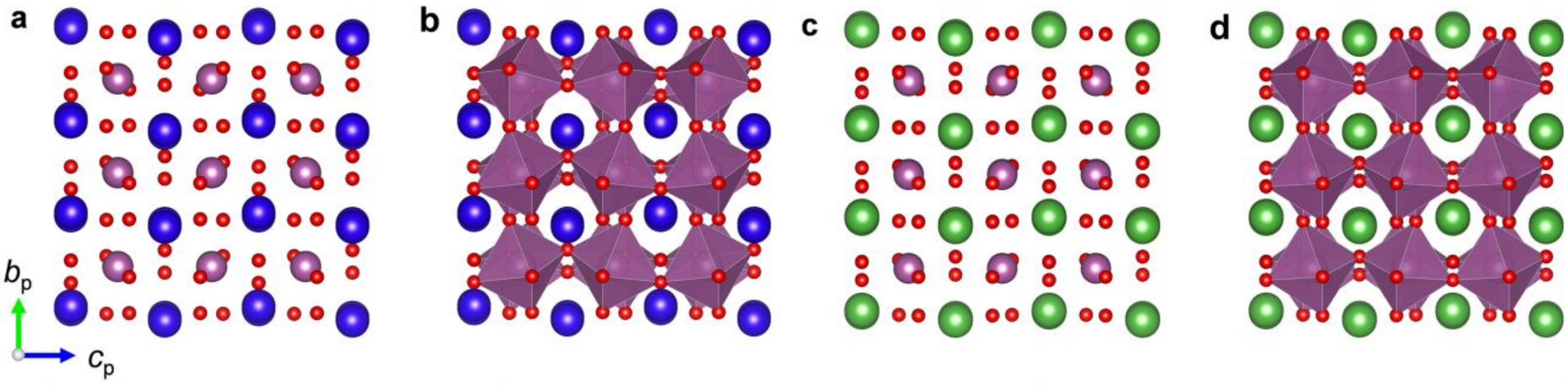

**e**

| | **$DyScO_3$** | **$LaScO_3$** |
| --- | --- | --- |
| Bandgap | ~ 5.7 eV | ~ 5.7 eV |
| Space group | *Pnma* | *Pnma* |
| $a_p \approx b_p \approx c_p$ | 3.954 Å | 4.053 Å |
| $\delta y_{Dy/La}$ | ± 23.99 pm | ±17.36 pm |
| Octahedral tilt angle $[100]_p$ | 14.29° | 11.21° |
| Volume of $ScO_6$ polyhedron | 12.122 $Å^3$ | 12.380 $Å^3$ |

**Figure S12.** Atomic structural models, band gaps, and crystallographic parameters of $[100]_p$-oriented $DyScO_3$ and $LaScO_3$ in their *Pnma* phases [2, 3]. a-d) Atomic structural model of $[100]_p$-oriented $DyScO_3$ (a,b) and $LaScO_3$ (c,d) in the *Pnma* phase and the corresponding models highlighting oxygen octahedra. e) The bandgaps and crystallographic parameters of $DyScO_3$ and $LaScO_3$ in their *Pnma* phases. The Dy and La atoms exhibit antiparallel shifts along the $b_p$ axis and $a_p$ axis, and the displacement value along the $b_p$ axis is denoted as $\delta y_{Dy/La}$. The spheres in the structural models denote Dy (blue), La (green), Sc (purple), and O (red), respectively.

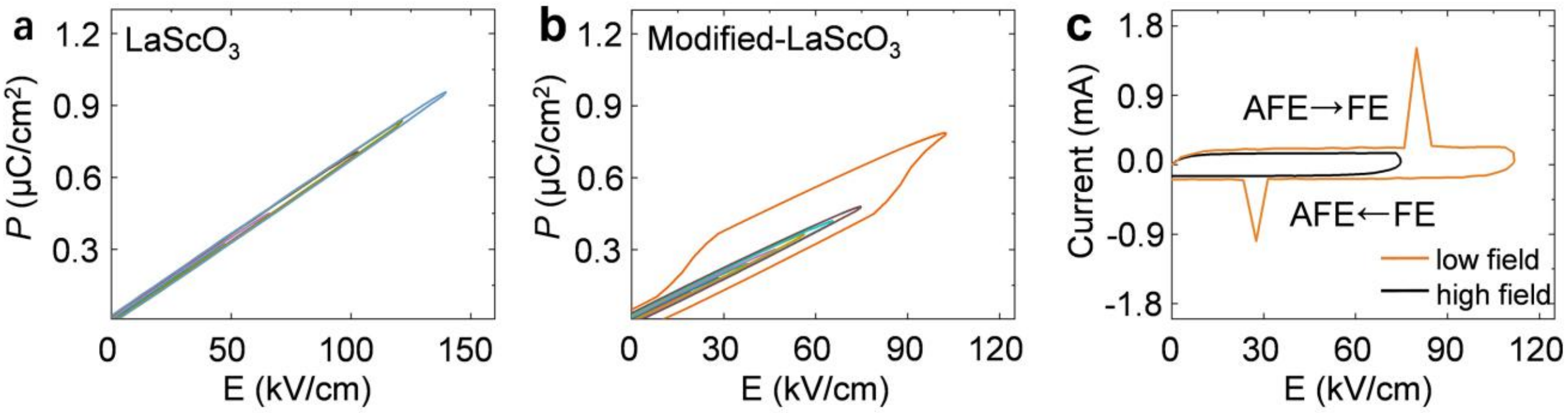

**Figure S13.** Direct macroscopic electrical characterization of $LaScO_3$ ceramics. a) The *P-E* curves of pure $LaScO_3$ ceramics under all accessible applied electric fields. b) The typical experimental AFE double *P-E* hysteresis loops of modified $LaScO_3$ ceramics. c) The distinct phase-switching current loop of modified $LaScO_3$ ceramics.

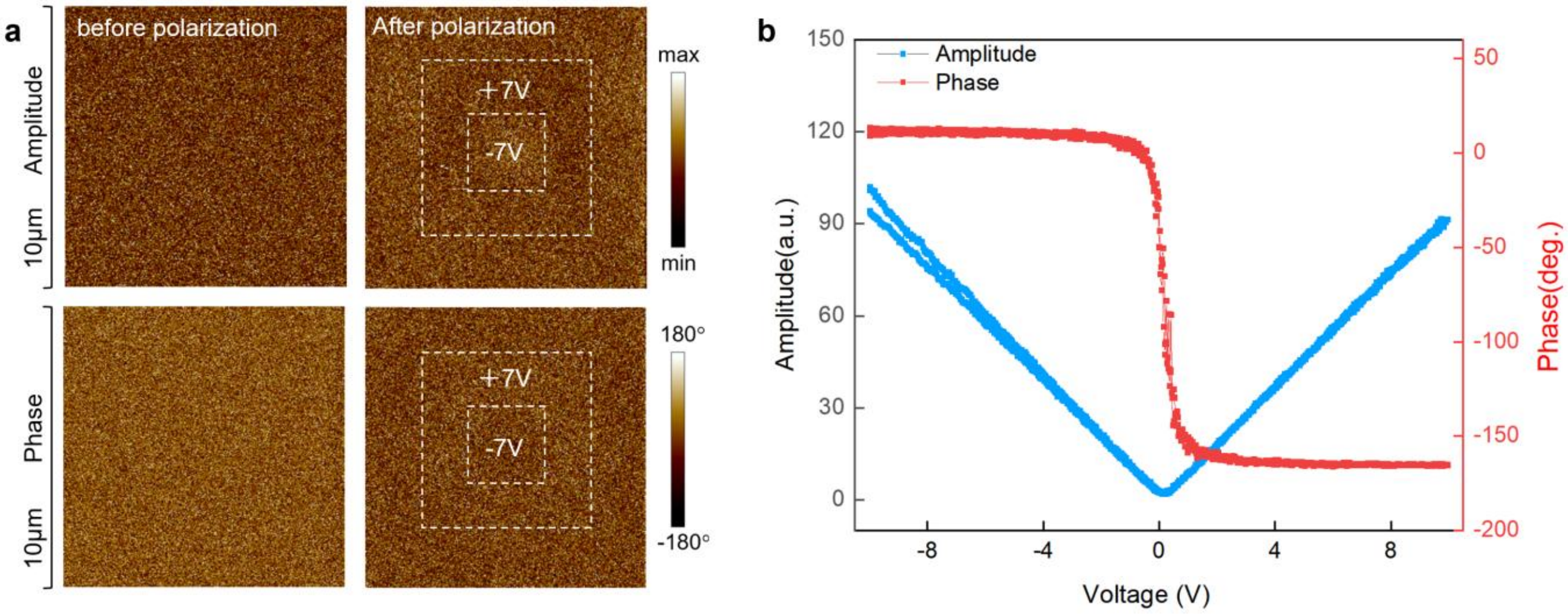

**Figure S14.** PFM data for 2 nm thick $LaAlO_3$ film. a) Vertical PFM (VPFM) amplitude maps for the $LaAlO_3$ (2nm) thin films measured at ± 7 V square regions. b) Amplitude and phase hysteresis loops for the films. For the 2 nm-thick $LaAlO_3$ film, polarization measurements were performed following a procedure identical to that adopted for the $DyScO_3$ film. The phase and amplitude images and hysteresis loops indicated that the $LaAlO_3$ film exhibits negligible ferroelectric behavior.